\documentclass[11pt,a4paper]{article}

\usepackage{authblk}
\usepackage[margin=1in]{geometry}
\usepackage[T1]{fontenc}
\usepackage{amsmath,amsthm,mathtools}
\usepackage[notext]{stix2}
\usepackage[type1,scale=.95]{plex-serif}
\usepackage[type1,scale=.86]{plex-mono}
\usepackage[type1,sfdefault,semibold,scale=.93]{plex-sans}
\usepackage{microtype}
\usepackage{booktabs,array,enumitem,needspace,placeins}
\usepackage{algorithm,algpseudocode}
\usepackage{caption}
\usepackage{xcolor,tikz}
\usetikzlibrary{arrows.meta,positioning,calc}
\usepackage[hidelinks,bookmarksnumbered]{hyperref}

\makeatletter
\AtBeginDocument{%
  \ifx\@author\@empty\ifx\@date\@empty
    \renewcommand{\@maketitle}{%
      \begin{center}{\LARGE\bfseries\@title\par}\end{center}\vskip 1em}%
  \fi\fi}
\makeatother

\DeclareCaptionFont{plexlabel}{\sffamily\fontseries{sbc}\selectfont}
\DeclareCaptionFont{plexcaption}{\rmfamily\itshape}
\AddToHook{env/table/begin}{\AddToHookNext{env/tabular/begin}{\ttfamily}}

\AtBeginDocument{%
  \DeclareFontShape{T1}{plxSans-TLF}{m}{sc}
    {<->ssub*plxSans-TLF/mediumcondensed/n}{}}

\definecolor{ink}{HTML}{162B36}
\definecolor{deep}{HTML}{12605F}
\definecolor{proofwarm}{HTML}{905B2F}
\definecolor{slate}{HTML}{425865}
\definecolor{hairline}{HTML}{B3C7C8}

\allowdisplaybreaks[2]
\setlist{topsep=4pt,itemsep=3pt,parsep=0pt}

\algrenewcommand\alglinenumber[1]{\scriptsize\ttfamily #1}

\AtBeginDocument{%
  \setlength{\abovedisplayskip}{8pt plus 2pt minus 3pt}%
  \setlength{\belowdisplayskip}{8pt plus 2pt minus 3pt}}

\theoremstyle{plain}
\newtheorem{lemma}{Lemma}
\newtheorem{theorem}[lemma]{Theorem}
\newtheorem{corollary}[lemma]{Corollary}

\newtheorem{definition}{Definition}
\newtheorem{fact}{Fact}

\usepackage{thmtools}
\usepackage{xspace}

\newcommand{\E}{\mathbb E}
\newcommand{\AQ}{\mathsf{AQ}}
\newcommand{\Oracle}{\mathsf{O}}
\newcommand{\SumCheck}{\textsc{Sum}}
\newcommand{\Disc}{\textsc{Disc}}
\newcommand{\Loss}{\textsc{PL}}
\newcommand{\OracleFamily}{\mathfrak E}
\newcommand{\SoundErr}{\operatorname{err}}
\newcommand{\aoqp}{\textsc{AOQC}\xspace}
\newcommand{\YES}{\mathsf{YES}}
\newcommand{\NO}{\mathsf{NO}}
\newcommand{\Prover}{\mathsf{P}}
\newcommand{\Verifier}{\mathsf{V}}
\newcommand{\Strat}{\mathsf D}
\newcommand{\D}{\overline{\mathbb D}}
\newcommand{\R}{\mathbb R}
\newcommand{\C}{\mathbb C}

\newcommand{\ep}{\varepsilon}
\newcommand{\coef}[1]{\lVert #1\rVert_{\mathrm{coef},1}}

\newcommand{\Arcsine}{\mathsf{Arcsine}}

\newcommand{\proofin}[2]{%
  \par\nobreak\noindent The proof is in
  \hyperref[pr:#2]{Appendix~\ref*{app:#1}}.\par}
\newcommand{\proofanchor}[1]{\phantomsection\label{pr:#1}}

\title{Precision and Query Complexity in Approximate Verification}
\author[1]{Rayne Holland\footnote{raynehollandphd@gmail.com}}
\author[1]{Jason Xue}
\affil[1]{CSIRO}
\date{}

\begin{document}
\maketitle
\begin{abstract}

Interactive proofs allow a (limited) verifier to outsource computation to a (powerful) untrusted prover.
The verifier can confidently achieve this paradigm of asymmetry by testing the prover on random queries to an input function.
Classical soundness proofs assume that these queries are answered exactly.
However, in numerical applications, verifier queries are constrained to finite precision and are therefore approximations.
This breaks classical soundness analysis.

The challenge for a verifier handling approximate information is that the error magnitude of an initially false claim can shrink (to the point that it is no longer detectable) through the execution of the protocol.
This can occur despite the prover passing all intermediate consistency checks.
To mitigate this challenge, imposed by an adversarial prover, the verifier has two courses of action.
The verifier can either utilize queries with higher accuracy or ask more (random) queries.
The exact trade-off between query precision and query volume is the object of study in this work.

We study this trade-off for the verification of the Boolean average of a polynomial in \(n\) variables of individual degree at most two. 
The verifier has oracle access to the input polynomial
Oracle queries have absolute error at most \(2^{-b}\) and the oracle query domain is restricted to either the complex disk $\D = \{z\in\C:|z|\le1\}$ or the real interval $I=[-1,1]$.
For \(K\in\{I,\D\}\) and \(1\le\lambda\le n\), we show that the least precision required for a single oracle query with perfect completeness and soundness error at most \(2^{-\lambda}\) is
\[
    b=\beta_K n+O(\sqrt{n\lambda}),
\]
where \(\beta_{\D}=1\) and \(\beta_I=2\log_2(1+\sqrt2)\approx2.5431\).
Significantly, at soundness error \(1/3\) and precision \(b=2n\), a single oracle query suffices on the complex disk \(\D\), whereas every interactive protocol with oracles restricted to the real interval \(I\) requires exponentially many queries.
More generally, for a precision deficit \(m=(n\beta_K-b)_+\), the optimal query count \(Q_K(n,b)\) satisfies \(\log(1+Q_K(n,b))=\Theta(1+m^2/n)\).
The precision benchmarks arise from a game in which the verifier samples points to expose a false claim and the prover samples polynomials to hide it.
\end{abstract}

\section{Introduction}
Interactive proofs allow a computationally limited verifier to delegate a computation to a powerful but untrusted prover~\cite{GMR89,lfkn,Shamir92,gkr,cmt}. 
The verifier's confidence, under this resource asymmetry, is achieved by reducing the evaluation of many sub-computations to a handful of random evaluations of an input function.
For example, to verify a claimed sum of the multivariate polynomial \(g\) over the Boolean hypercube, the sum-check verifier~\cite{lfkn} evaluates \(g\) at just one random point \(r\).
Under this reduction, the prover supplies a sequence of simpler claims (in the form of univariate polynomials), and the verifier checks that each is consistent with the last.
This sequence of intermediate claims reduces to a final claim $C$ of the value $g(r)$.
A soundness argument states that, if an adversarial prover \emph{both} produces a false initial claim and passes all intermediate consistency checks, then, with high probability, $C \neq g(r)$.

Classical soundness proofs rely on exact arithmetic \cite{thaler}. 
However, in numerical applications, the values reported by an honest prover
may be rounded~\cite{aharonovgreen,green}, and the verifier's independent
checks may themselves rely on finite-precision arithmetic~\cite{ji,tao}
or on approximate oracle evaluations~\cite{plaskota}.
Thus, classical soundness breaks if two possible claims lie within the (indistinguishable) error tolerance of the same reply. 
Against this challenge, the focus of recent work is to extend interactive verification to computations performed at finite precision \cite{chen,bitan,wizards}. 

On a sum-check protocol for approximate computations, Bitan \textit{et al.} \cite{bitan} demonstrate that a large error in the initial claim can become small during the interaction. 
A dishonest prover can satisfy intermediate consistency checks while reducing the discrepancy between each intermediate claim and its true value. 
By the time the verifier evaluates the input polynomial at a random point, to constitute the final consistency check, the discrepancy may fit entirely within the error tolerance of the protocol.

To mitigate this harm, the verifier can reduce the soundness error through two courses of action.
On the one hand, the verifier can acquire a more accurate approximation of the final random polynomial evaluation, making smaller discrepancies detectable.
On the other hand, it can ask for more random polynomial evaluations, by repeating the protocol, giving it more chances to detect a discrepancy. 
For a fixed soundness error, this trade-off between the volume and accuracy of information acquired by the verifier is the object of study in this paper. 

\subsection{Approximate Oracle Query Complexity}

A \emph{verification problem} specifies a hidden function, a public claim, and the conditions under which the verifier must accept or reject. 
Under our model of interactive proofs, the verifier may interact with a prover who knows the input function and may adaptively query the input function through an oracle whose replies have absolute error at most \(2^{-b}\). 
For a fixed precision \(b\) and query domain, we define \emph{approximate oracle query complexity} (\aoqp) as the minimum worst-case number of oracle calls over all protocols meeting the required completeness and soundness guarantees.

We evaluate the \aoqp of the \emph{Boolean polynomial-sum} verification problem.
Under this problem, the prover produces the public claim \(H\) of the average of a hidden real polynomial \(g\) over \(\{-1,1\}^n\). 
To apply \aoqp, we fix the following accept or reject conditions.
An honest prover must be able to convince the verifier of a correct claim with probability one and if the claim is wrong by at least one, every prover must be rejected with probability at least \(1-\sigma\).
We consider two choices for the query domain of each query coordinate, taking either the real interval \(I=[-1,1]\) or the complex unit disk \(\D=\{z\in\C:|z|\le1\}\). 

Under this model parties exchange exact messages, and the verifier specifies its queries exactly. 
Only the oracle reply is approximate.

\subsection{Main results}\label{sec:results}
For \(K\in\{I,\D\}\), the verifier queries points in \(K^n\). 
We obtain tight query bounds by reducing \aoqp to a game between the verifier and prover, waged through choices of sampling laws.
The verifier chooses a distribution on oracle query points designed to make false claims easy to detect. 
A ``good'' sampling choice for the verifier reduces the number of necessary oracle queries and, thereby, provides the upper bound on the query count. 
In contrast, the adversarial prover chooses a distribution over (hidden) input polynomials, with average one over Boolean inputs, that are difficult to distinguish from the zero polynomial at any point an arbitrary verifier might query. 
A ``bad'' input distribution for the verifier increases the number of necessary oracle queries and, thereby, provides the lower bound on the query count. 
We show that the optimal choices of the two sampling laws lead to the same precision benchmark.

We first investigate the precision required for a single oracle evaluation. 
Write \(b(n,\sigma)\ge 2\) for the least integer precision at which one oracle query suffices for a protocol with perfect completeness and soundness error at most \(\sigma\). 
Higher precision only restricts the set of admissible oracle replies, so a protocol that works at one precision continues to work at every higher precision.

For polynomials of individual degree at most two, the \emph{precision benchmark} \(\beta_K\) is one bit per variable on $\D$ and \(2\log_2(1+\sqrt2)\approx2.5431\) bits per variable on $I$.

\begin{theorem}\label{p:one-query}
For \(K \in \{I,\D\} \), and \(1\le\lambda\le n\),
\[
 b(n,2^{-\lambda})=n\beta_K+O(\sqrt{n\lambda}).
\]
\end{theorem}
\noindent
Thus, when \(\lambda=o(n)\), the required precision per variable tends to \(\beta_K\).

We now fix the soundness error at \(1/3\) and ask how many additional queries compensate for lower precision.
Write \(Q_K(n,b)\) for the minimum query count at this soundness error and \(m=(n\beta_K-b)_+\) for the \emph{precision deficit}, where \(x_+=\max\{x,0\}\).

\begin{theorem}\label{th:trade}
For \(K \in \{I,\D\}\), and integers \(n\ge1,b\ge2\),
\[
 \log(1+Q_K(n,b))=\Theta(1+m^2/n).
\]
\end{theorem}
\noindent
A constant number of oracle queries recovers a precision deficit of order \(\sqrt n\), while a linear precision deficit requires exponentially many oracle queries. Table~\ref{tab:deficit} states the different complexity regimes.

The same oracle accuracy can lie above the precision benchmark for $\D$ and a linear distance below the precision benchmark for $I$. 
This occurs, for example, at \(b=2n\).
\begin{theorem}\label{th:separation}
For all sufficiently large \(n\), at precision \(b=2n\),
\[
 Q_{\D}(n,2n)=1
 \quad\text{and}\quad
 Q_I(n,2n)=\exp(\Omega(n)).
\]
\end{theorem}

\subsection{Contributions}

\begin{table}[!t]
  \centering
  \small
  \begin{tabular}{@{}c@{\qquad}c@{}}
    \toprule
    \texttt{Precision deficit} \(m\) & \texttt{Queries} \(Q_K(n,b)\) \\
    \midrule
    \(O(\sqrt{n})\)             & \(O(1)\)            \\
    \(\Theta(\sqrt{n\log n})\) & \(n^{\Theta(1)}\)   \\
    \(\Theta(n)\)               & \(\exp(\Theta(n))\) \\
    \bottomrule
  \end{tabular}
  \caption{Query count at soundness \(1/3\) for \(m=(n\beta_K-b)_+\).}
  \label{tab:deficit}
\end{table}

We introduce \aoqp to study how the minimum number of trusted oracle evaluations required by an interactive verifier depends on the precision of each oracle reply. 
To our knowledge, we give the first tight characterization of this trade-off for verifying Boolean polynomial sums with real or complex queries.
Bitan et al. established different soundness bounds for real and complex challenges in an approximate sum-check protocol~\cite{bitan}, leaving open whether a different protocol using only real queries could match the query complexity achieved with complex queries. 
Our lower bound resolves this question for the Boolean polynomial-sum verification problem, establishing an exponential separation in \aoqp as the input size increases.

\subsection{Paper Structure}

The remainder of the paper is organized as follows.
Section~\ref{sec:model} defines \aoqp and specializes it to Boolean polynomial sums.
Section~\ref{sec:reductions} uses a variation of an approximate sum-check protocol to bound \(Q_K(n,b)\) from above in terms of the verifier's sampling law for oracle queries.
Section~\ref{sec:lower} gives a lower bound on \(Q_K(n,b)\) in terms of the prover's sampling law for hidden input polynomials.
Section~\ref{sec:optimization} identifies optimal sampling laws for the resulting query complexity game.
Section~\ref{sec:products} uses these laws to prove Theorems~\ref{p:one-query}, \ref{th:trade}, and~\ref{th:separation}.
Section~\ref{sec:scope} reviews related work and Section~\ref{sec:discussion} concludes with directions for future work.

\section{Preliminaries}\label{sec:model}
In this section, we define \aoqp for a general verification problem and specialize it to Boolean polynomial sums.
In addition, we state the probability bounds used throughout the paper.

\subsection{Verification Problems}

\begin{definition}
Let \(\mathcal F\) be a class of scalar-valued functions on a domain \(X\), and let \(\mathcal C\) be a set of public claims. 
A verification problem \(\mathcal R=(\mathcal F,\mathcal C,\YES,\NO)\) specifies disjoint relations \(\YES,\NO\subseteq\mathcal F\times\mathcal C\). 
An instance of a verification problem has hidden function \(g\) and public claim \(H\). 
Either verdict is permitted outside the two relations.
\end{definition}
\noindent
For a well-defined verification problem, $(g,H) \in \YES$ if the claim $H$ is correct (or has sufficiently low error) for the input function $g$.

The verifier obtains evaluations of \(g\) through an oracle. 
We specify its access by a query domain \(K\subseteq X\) and a scalar reply space \(\mathbb F\), either \(\R\) or \(\C\), containing \(g(K)\) for each \(g\in\mathcal F\). 
We assign the oracle a precision \(b\), measured in bits of absolute accuracy.
\begin{definition}\label{def:oracle}
Put \(\ep=2^{-b}\). 
A \(b\)-bit oracle for \(g\) on \(K\) is a fixed map \(\Oracle:K\to\mathbb F\) satisfying, for every \(x\in K\),
\begin{align*}
 |\Oracle(x)-g(x)|\le\ep.
\end{align*}
At fixed \(K,b\), write \(\OracleFamily_g\) for the set of admissible oracles.
\end{definition}

The exact restriction of \(g\) is admissible. 
Other oracles may make systematic errors. 
Query coordinates, prover messages and local arithmetic are exact throughout the model.

\subsection{Valid protocols and their query cost}
A protocol \(\Pi\) fixes the rules of interaction (before the input instance is chosen) through a verifier algorithm \(\Verifier\) and prover algorithm \(\Prover\). 
The verifier $\Verifier$ knows the public problem, the oracle parameters, and the claim \(H\). 
It may use its private tape, the exchanged messages, and its own oracle queries  to choose each subsequent action. 
The prover \(\Prover\) knows \(g\) and \(H\), uses an independent private tape, and learns a query or reply only if $\Verifier$ discloses it. 
$\Verifier$ may query at any stage of the interaction. 
It rejects on malformed messages and halts almost surely against every permitted prover and oracle.

For fixed \(\Pi\), an \emph{execution} is specified by the tuple \(\mathcal I=(g,H,\Verifier,\Prover,\Oracle)\), where \(\Oracle\in\OracleFamily_g\). Write \(\Pi(\mathcal I)\to1\) for acceptance and \(\Pi(\mathcal I)\to0\) for rejection. 
The tuple fixes the strategies and the oracle independently of the random tapes. 
Probabilities are over those tapes. We assume all maps defining the execution are measurable. 
Note that, of the two parties, only the prover is given \(g\).


\begin{definition}
For \(0\le\sigma<\alpha\le1\), a protocol \(\Pi\) is \((\alpha,\sigma)\)-valid for \(\mathcal R\) at \((K,b)\) if it satisfies the following conditions.
\begin{itemize}
 \item \emph{Completeness.} For every \((g,H)\in\YES\) there exists a prover \(\Prover\) such that for every \(\Oracle\in\OracleFamily_g\), the execution \(\mathcal I=(g,H,\Verifier,\Prover,\Oracle)\) satisfies
 \begin{align*}
   \Pr[\Pi(\mathcal I)\to1]&\ge\alpha.
 \end{align*}
 \item \emph{Soundness.} For every \((g,H)\in\NO\), every prover \(\Prover^*\) and every \(\Oracle\in\OracleFamily_g\), the attack \(\mathcal A=(g,H,\Verifier,\Prover^*,\Oracle)\) satisfies
 \begin{align*}
   \Pr[\Pi(\mathcal A)\to1]&\le\sigma.
 \end{align*}
\end{itemize}
\end{definition}
Completeness requires a single honest strategy for each true instance that works for every admissible oracle. 
We write \(\SoundErr(\Pi)=\sup_{\mathcal A}\Pr[\Pi(\mathcal A)\to1]\) for the soundness error, where the supremum ranges over the set of prover attacks.

With definitions of verification problems, oracles, and protocols at hand, we are now in a position to define \aoqp. 
\begin{definition}
The query bound \(q(\Pi)\) is the least nonnegative integer bounding the number of oracle calls on every finite execution prefix.
If no finite bound exists, set \(q(\Pi)=\infty\).
\end{definition}
\begin{definition}
The approximate oracle query complexity of \(\mathcal R\) at access \((K,b)\) and correctness parameters \((\alpha,\sigma)\) is
\begin{align*}
 \AQ_K(\mathcal R,b;\alpha,\sigma)
    =\inf\bigl\{q(\Pi):\Pi\text{ is }(\alpha,\sigma)\text{-valid for }\mathcal R
                                      \text{ at }(K,b)\bigr\},
\end{align*}
with \(\inf\varnothing=\infty\).
\end{definition}

\subsection{Boolean polynomial-sum verification}\label{sec:sum-problem}
We now fix the verification problem studied throughout the paper. 
For \(g(\mathbf z)=\sum_{\mathbf a}g_{\mathbf a}\prod_{j=1}^nz_j^{a_j}\), let \(\coef g=\sum_{\mathbf a}|g_{\mathbf a}|\). For integers \(n,d\ge1\) the hidden input class is
\begin{align*}
 \mathcal F_n^d=\{g\in\R[z_1,\ldots,z_n]:\deg_{z_j}g\le d\text{ for all }j,\ \coef g\le2^n\}.
\end{align*}
We define the Boolean average of \(g\) by
\begin{align*}
 A(g)=2^{-n}\sum_{\mathbf x\in\{-1,1\}^n}g(\mathbf x).
\end{align*}

\begin{definition}\label{def:instance}
The problem \(\mathcal R_n^d\) has hidden input \(g\in\mathcal F_n^d\) and public claim \(H\in\R\) with \(|H|\le2^n+1\). 
The $\YES/\NO$ promises are
\begin{itemize}
 \item \((g,H)\in\YES\) if and only if \(H=A(g)\).
 \item \((g,H)\in\NO\) if and only if \(|H-A(g)|\ge1\).
\end{itemize}
\end{definition}
\noindent
The oracle's query domain is \(K^n\), where \(K\) is the real interval \(I=[-1,1]\) or the complex unit disk \(\D=\{z\in\C:|z|\le1\}\).

For simplicity of presentation, we take \(d=2\), the first nontrivial individual degree bound.
For multilinear \(g\), averaging over each Boolean coordinate sets it to zero, so \(A(g)=g(\mathbf 0)\).
At precision \(b\ge2\), a single query at the origin therefore suffices on either domain.
Indeed, \(|H-\Oracle(\mathbf 0)|\le\ep\) on a \(\YES\) instance and \(|H-\Oracle(\mathbf 0)|\ge1-\ep>\ep\) on a \(\NO\) instance.
Section~\ref{sec:discussion} discusses how the same techniques can be extended to higher degrees.
We write \(\mathcal F_n=\mathcal F_n^2\) for the hidden input class and \(\mathcal R_n=\mathcal R_n^2\) for the verification problem.
Thus, for integers \(b\ge2\) we study the value \(\AQ_{K^n}(\mathcal R_n,b;1,\sigma)\).

\subsection{Probabilistic preliminaries}
For a random variable \(X\), write \(\|X\|_2=(\E|X|^2)^{1/2}\).
\begin{fact}[Markov's inequality]\label{f:markov}
If \(X\ge0\) and \(t>0\), then \(\Pr(X\ge t)\le \E X/t\).
\end{fact}
\begin{fact}[Cauchy--Schwarz inequality]\label{f:cs}
For square-integrable \(X,Y\), \(\E|XY|\le\|X\|_2\|Y\|_2\). In particular \(\|X+Y\|_2\le\|X\|_2+\|Y\|_2\).
\end{fact}
\begin{fact}[Tonelli's theorem]\label{l:tonelli}
Let \((S,\mu)\) and \((T,\nu)\) be \(\sigma\)-finite measure spaces. 
If \(F:S\times T\to[0,\infty]\) is measurable for the product \(\sigma\)-algebra, then
\begin{align*}
 \int_{S\times T} F\,d(\mu\otimes\nu)
 =\int_S\!\int_T F(s,t)\,d\nu(t)\,d\mu(s)
 =\int_T\!\int_S F(s,t)\,d\mu(s)\,d\nu(t).
\end{align*}
\end{fact}

\begin{fact}[Second moment of a martingale sum {\cite[Prop.~1.5.1]{lawler}}]\label{l:successive-means}
Let \(\mathscr F_0\subseteq\cdots\subseteq\mathscr F_n\) record the information available over time. 
Suppose each \(U_j\) is real, integrable and \(\mathscr F_j\)-measurable, with \(\E[U_j\mid\mathscr F_{j-1}]=0\) and \(\E U_j^2\le v\). Then \(M=\sum_{j=1}^n U_j\) satisfies
\begin{itemize}
 \item \(\E M^2=\sum_{j=1}^n\E U_j^2\le nv\).
 \item \(\Pr(|M|\ge t)\le nv/t^2\) for every \(t>0\) 
\end{itemize}
\end{fact}

\section{Upper bound}\label{sec:reductions}
To upper-bound \(\AQ_{K^n}(\mathcal R_n,b;1,\sigma)\), it suffices to give one \((1,\sigma)\)-valid protocol. 
We use a variant of approximate sum-check \cite{bitan}. 
The key question addressed in this section is how much the discrepancy in a false sum-check claim can shrink, as it passes through the intermediate consistency checks, before the first oracle query.

\subsection{Approximate sum-check}\label{sec:averaged}
\begin{algorithm}[!t]
\caption{Verifier algorithm $\Verifier$ for  \(\SumCheck_{\mathcal S}\)}\label{alg:sumcheck}
\begin{algorithmic}[1]
\Statex \textbf{Public inputs} \(n,K,b,H\).
\Statex \textbf{Access} \(\Prover\) knows \(g\in\mathcal F_n\) and \(\Verifier\) can query \(\Oracle\).
\State Select challenge law $\mathcal S$
\State Set \(s\gets H\).
\For{\(j=1,\ldots,n\)}
  \State Receive \(M_j\) from \(\Prover\). Reject on abort or a malformed coefficient tuple.
  \If{\(\deg M_j>2\) \textbf{or} \(L(M_j)\ne s\)}
    \State Reject and halt.
  \EndIf
  \State Draw \(R_j\sim\mathcal S\) independently and announce \(R_j\).
  \State Set \(s\gets M_j(R_j)\).
\EndFor
\State Query \(y\gets\Oracle(R_1,\ldots,R_n)\).
\State Accept if \(|s-y|\le 2^{-b}\), and reject otherwise.
\end{algorithmic}
\end{algorithm}

Pseudocode for the following procedure is provided in Algorithm~\ref{alg:sumcheck}.
For input polynomial $g$, the prover $\Prover$ begins by sending the claim $H$ of the value $A(g)$ to the verifier $\Verifier$.
In the first round, \(\Prover\) sends a univariate polynomial \(M_1\) claiming to be  
\begin{align*}
 T_1(z)&=2^{-(n-1)}\sum_{(x_2,\ldots,x_n)\in\{-1,1\}^{n-1}}g(z,x_2,\ldots,x_n).
\end{align*}
That is, the average of \(g\) with the first coordinate fixed.
Write \(L(p)=(p(-1)+p(1))/2\) for the Boolean endpoint mean of the univariate polynomial \(p\). 
Averaging over the first coordinate restores the original sum,
\begin{align*}
 L(T_1)&=\tfrac12\sum_{x_1\in\{-1,1\}}T_1(x_1)\\
 &=2^{-n}\sum_{\mathbf x\in\{-1,1\}^n}g(\mathbf x)=A(g).
\end{align*}
$\Verifier$ sets $s_0 = H$ and rejects if the encoding is malformed, the degree of $M_1$ exceeds \(2\), or \(L(M_1)\ne s_0\). 
Otherwise, $\Verifier$ draws \(R_1\) from a (public) distribution \(\mathcal S\) on \(K\), called the \emph{challenge law}.
$\Verifier$ sends \(R_1\) to $\Prover$ and sets \(s_1=M_1(R_1)\). 
The updated claim now concerns the average of \(g(R_1,\cdot)\) over the remaining Boolean coordinates.

In round \(j>1\), write \(\mathbf R_{<j}=(R_1,\ldots,R_{j-1})\) and let \(\mathbf x_{>j}\) denote the remaining \(n-j\) Boolean coordinates. 
$\Prover$ sends $\Verifier$ the polynomial \(M_j\) claiming to equal
\begin{align*}
 T_j(z)&=2^{-(n-j)}\sum_{\mathbf x_{>j}\in\{-1,1\}^{n-j}}
       g(\mathbf R_{<j},z,\mathbf x_{>j}).
\end{align*}
Averaging over the current coordinate gives
\begin{align*}
 L(T_j)&=2^{-(n-j+1)}\sum_{x_j\in\{-1,1\}}\sum_{\mathbf x_{>j}\in\{-1,1\}^{n-j}}
 g(\mathbf R_{<j},x_j,\mathbf x_{>j})\\
 &=T_{j-1}(R_{j-1}).
\end{align*}
Subsequently, $\Verifier$ checks \(L(M_j)=s_{j-1}\) with the same degree and encoding requirements as in round one. 
If the checks pass, $\Verifier$ announces a fresh independent sample \(R_j\sim\mathcal S\) and sets \(s_j=M_j(R_j)\). 

At the start of round $n$, the reduced polynomial is
\[
T_n(z)=g(R_1,\ldots,R_{n-1},z).
\]
Thus, evaluating it at the last challenge gives
\[
T_n(R_n)=g(R_1,\ldots,R_{n-1},R_n)=g(\mathbf R).
\]
This is the first time $\Verifier$ requires a value of the hidden input polynomial. 
Consequently, $\Verifier$ queries \(y=\Oracle(\mathbf R)\) and accepts exactly when \(|s_n-y|\le\ep\).
Write \(\SumCheck_{\mathcal S}\) for the resulting protocol.

For each message, $\Prover$ sends exact coefficients to specify each univariate polynomial $M_j$. 
This allows \(\Verifier\) to compute both \(L(M_j)\) and \(M_j(R_j)\) exactly.
The approximation enters at the terminal call to \(\Oracle\).
The approximate sum-check protocol of Bitan \textit{et al.}~\cite{bitan} also allows finite precision in prover messages and local verifier computations.

Write \(e_0=H-A(g)\) for the initial discrepancy.
After a round $j$ that passes local consistency checks, the propagated discrepancy is
\begin{align}
 e_j=s_j-T_j(R_j).\label{eq:actual-errors}
\end{align}
In particular \(e_n=s_n-g(\mathbf R)\) at the terminal check.
\begin{lemma}\label{l:honest}
For every challenge law \(\mathcal S\), the (honest) algorithm $\Prover$, which sends $H=A(g)$ a priori and \(M_j=T_j\) at each round, achieves perfect completeness for every admissible oracle.
\end{lemma}
\begin{proof}
Each \(T_j\) has degree at most \(2\), since it is an average of polynomials of degree at most \(2\) in the current coordinate.
The first endpoint check passes because \(L(M_1)=L(T_1)=A(g)=H\).
For \(j<n\), the next endpoint check passes because
\[
  L(M_{j+1})=L(T_{j+1})=T_j(R_j)=s_j.
\]
Finally, \(s_n=T_n(R_n)=g(\mathbf R)\), so every admissible oracle reply \(y\) satisfies
\[
  |s_n-y|=|g(\mathbf R)-y|\le\ep.
\]
The verifier therefore accepts for every realization of the challenges.
\end{proof}

\subsection{Discrepancy propagation}

Recall that, to upper bound \(\AQ_{K^n}(\mathcal R_n,b;1,\sigma)\), we require a $(1,\sigma)$-valid protocol.
To bound the soundness error of \(\SumCheck_{\mathcal S}\), we first express what one consistent round does to the claim discrepancy. 
Fix a \(\NO\) instance \((g,H)\), a prover strategy \(\Prover^*\), and a round \(j\) that passes the local consistency check.
The current scalar claim is \(s_{j-1}\) and the current claim discrepancy is
\begin{align}
 L(M_j-T_j)
   &=L(M_j)-L(T_j) \nonumber\\
   &=s_{j-1}-L(T_j) \nonumber\\
   &=\begin{cases}
      H-A(g),&j=1,\\
      s_{j-1}-T_{j-1}(R_{j-1}),&j>1
     \end{cases} \nonumber \\
   &=e_{j-1}.   \label{eq:consistency}
\end{align}
When \(e_{j-1}\ne0\), we can separate its magnitude from the shape of the discrepancy polynomial. 
Define the \emph{normalized discrepancy factor}
\begin{align*}
 p_j=\frac{M_j-T_j}{e_{j-1}}.
\end{align*}
Write \(\mathcal P=\{p\in\C[z]:\deg p\le 2,\ L(p)=1\}\) for the set of low degree polynomials with endpoint mean $1$. 
Equation~\eqref{eq:consistency} implies that \(p_j\in\mathcal P\).
Each normalized discrepancy factor $p_j$ is fixed before \(\Verifier\) draws \(R_j\).

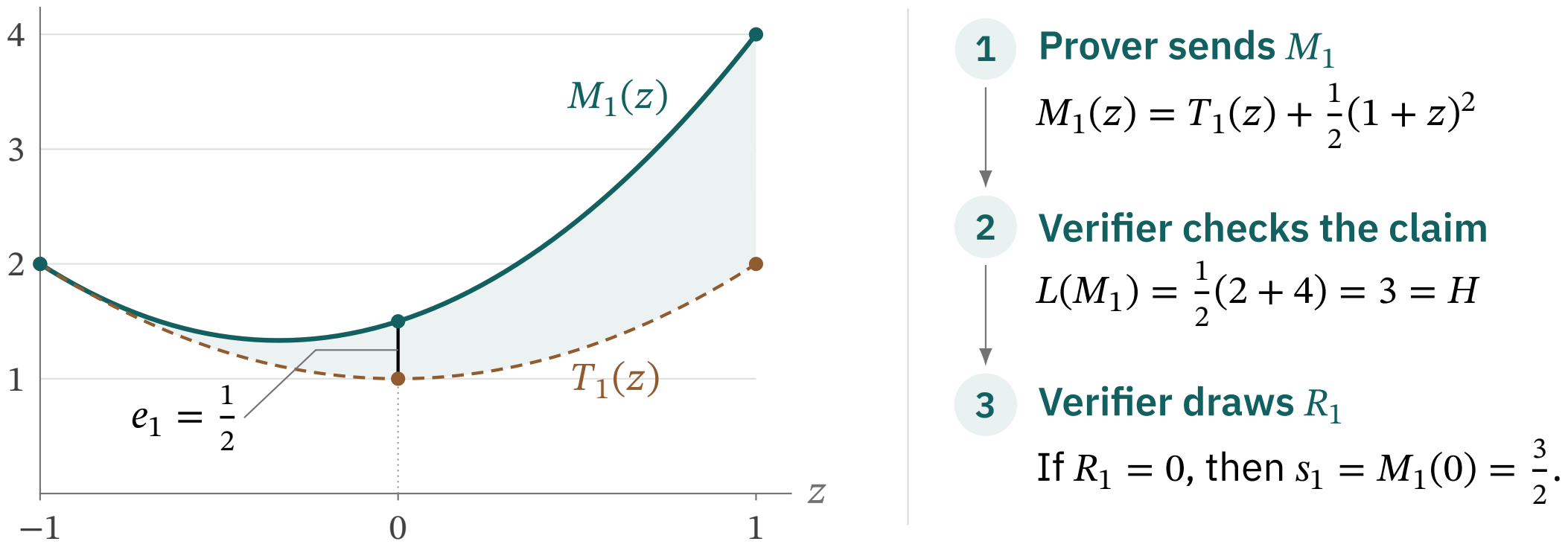
\begin{figure}[!t]
\centering
\begin{tikzpicture}[x=1cm,y=1cm,font=\small,
  tick/.style={font=\footnotesize,text=black!75},
  stage/.style={anchor=west,font=\small\bfseries,text=deep},
  note/.style={anchor=west,inner sep=0pt},
  arr/.style={-{Latex[length=1.6mm]},black!55}]
\begin{scope}[shift={(3.55,0.30)},x=3.18cm,y=1.02cm]
  \foreach \v in {1,2,3,4}{
    \draw[black!12] (-1,\v)--(1,\v);
    \node[tick,left] at (-1,\v) {\(\v\)};
  }
  \draw[black!55] (-1,4.24)--(-1,0)--(1.1,0) node[right] {\(z\)};
  \foreach \x in {-1,0,1}{
    \draw[black!55] (\x,0)--(\x,-.06) node[below,tick] {\(\x\)};
  }
  \fill[deep!8] plot[domain=-1:1,samples=61] (\x,{1+\x*\x+0.5*(1+\x)*(1+\x)})
    --plot[domain=1:-1,samples=61] (\x,{1+\x*\x})--cycle;
  \draw[deep,very thick] plot[domain=-1:1,samples=61] (\x,{1+\x*\x+0.5*(1+\x)*(1+\x)});
  \draw[proofwarm,thick,densely dashed] plot[domain=-1:1,samples=61] (\x,{1+\x*\x});
  \node[deep,above left,inner sep=2pt] at (.78,3.21) {\(M_1(z)\)};
  \node[proofwarm,below right,inner sep=1pt] at (.47,1.20) {\(T_1(z)\)};
  \draw[black!40,densely dotted] (0,0)--(0,1);
  \draw[black,thick] (0,1)--(0,1.5);
  \draw[black!55] (0,1.25)--(-.23,1.25)--(-.43,.66);
  \node[anchor=east,inner sep=1pt] at (-.43,.66) {\(e_1=\tfrac12\)};
  \foreach \x/\y in {0/1,1/2,-1/2}
    \fill[proofwarm] (\x,\y) circle[radius=1.8pt];
  \foreach \x/\y in {0/1.5,1/4,-1/2}
    \fill[deep] (\x,\y) circle[radius=1.8pt];
\end{scope}
\draw[black!15] (8.08,.02)--(8.08,4.61);
\foreach \y/\k in {4.25/1,2.67/2,1.09/3}{
  \node[circle,fill=deep!9,text=deep,inner sep=2.6pt,font=\footnotesize\bfseries] at (8.77,\y) {\k};
}
\draw[arr] (8.77,3.91)--(8.77,3.01);
\draw[arr] (8.77,2.33)--(8.77,1.43);
\node[stage] at (9.10,4.25) {Prover sends \(M_1\)};
\node[note] at (9.21,3.66) {\(M_1(z)=T_1(z)+\tfrac12(1+z)^2\)};
\node[stage] at (9.10,2.67) {Verifier checks the claim};
\node[note] at (9.21,2.08) {\(L(M_1)=\tfrac12(2+4)=3=H\)};
\node[stage] at (9.10,1.09) {Verifier draws \(R_1\)};
\node[note] at (9.21,.50) {If \(R_1=0\), then \(s_1=M_1(0)=\tfrac32\).};
\end{tikzpicture}
\caption{
A false claim passes the first check. 
Set $p_1(z)=\tfrac{1}{2}(1+z)^2\in \mathcal{P}$.
For \(g(x,y)=x^2+y^2\), the Boolean average is \(2\), but \(\Prover\) claims \(H=3\) and sends \(M_1 = T_1 + p_1\) with \(L(M_1)=H\). 
The shaded gap between \(M_1(z)\) and the true polynomial \(T_1(z)=z^2+1\) has endpoint mean \(e_0=H-A(g)=1\).
At the illustrated challenge \(R_1=0\), the discrepancy falls to
\(e_1=M_1(R_1)-T_1(R_1)= p_1(R_1)e_0 =3/2-1=1/2\).
}
\label{fig:round-gap}
\end{figure}

Suppose round \(j\) passes the local checks and \(e_{j-1}\ne 0\).
$\Verifier$ sets \(s_j=M_j(R_j)\), while the true value at the same
challenge is \(T_j(R_j)\). 
Thus, 
\begin{align}
  e_j
    &= s_j-T_j(R_j)                   \nonumber    \\
    &= M_j(R_j)-T_j(R_j)                \nonumber   \\
    &= (M_j-T_j)(R_j)                    \nonumber   \\
    &= e_{j-1}p_j(R_j).                   \label{eqn:disc_prop}
\end{align}
The discrepancy factor \( p_j(w)=(1+w)^2/2\) shows what $\Prover$ can gain from this freedom. 
Since \(L(p_j)=1\), the message \(M_j=T_j+e_{j-1}p_j\) passes the endpoint check. 
Subsequently, by \eqref{eqn:disc_prop}, the challenge $R_j = 0$ halves the discrepancy.
Figure~\ref{fig:round-gap} visualizes this phenomenon for the first round of a two-variable example.

The oracle comparison $\Oracle(\mathbf R) \overset{?}{=} s_n$ detects a terminal discrepancy $e_n \neq 0$ only after accounting for its own numerical error. 
For an acceptance tolerance \(\tau\),
\begin{align}
 |e_n|=|s_n-g(\mathbf R)|>\tau+\ep
       \Longrightarrow
 |s_n-\Oracle(\mathbf R)|\ge|s_n-g(\mathbf R)|-\ep>\tau.\label{eq:detectable}
\end{align}
For \(\SumCheck_{\mathcal S}\), the tolerance is \(\tau=\ep\).
Therefore, \(|e_n|>2\ep\) forces rejection. 

\subsection{The sequential discrepancy game}
To provide a bound on the soundness error of \(\SumCheck_{\mathcal S}\), we now construct an adversarial game $\Disc$, wherein $\Prover$ attempts to reduce a terminal error discrepancy below a threshold.
The goal of $\Verifier$ is to prevent this from happening.
$\Verifier$ begins $\Disc$ by selecting a challenge law $\mathcal S$ and $\Prover$ responds by selecting a strategy $\Strat$ that generates normalized discrepancy factors.

Let \(\mathcal D\) denote the class of factor strategies for $\Disc$.
The game begins with initial discrepancy $E_0 = 1$.
At each round $j$, $\Prover$, on the (adaptive) strategy \(\Strat=(\Strat_1,\ldots,\Strat_n)\in\mathcal D\) commits to the discrepancy factor $p_j = \Strat_j(\mathbf R_{<j}) \in \mathcal P$.
Subsequently $\Verifier$ samples the challenge $R_j\sim \mathcal{S}$ and the updated discrepancy becomes 
\[
    E_j = E_{j-1}p_j(R_j).
\]
For predefined threshold $\tau$, after $n$ rounds, $\Verifier$ wins if $|E_n|>\tau$.
Otherwise, $\Prover$ is awarded the win.
The full procedure $\Disc^{\Strat}_{\mathcal{S}}(n,\tau)$ is formalized in Algorithm~\ref{alg:discrepancy}.

\begin{algorithm}[!t]
\caption{Sequential discrepancy game \(\Disc_{\mathcal S}^{\Strat}(n,\tau)\)}\label{alg:discrepancy}
\begin{algorithmic}[1]
\Statex \textbf{Parameters} horizon \(n\) and threshold \(\tau>0\).
\State $\Verifier$ selects challenge law $\mathcal{S}$
\State $\Prover$ selects factor strategy \(\Strat\in\mathcal D\)
\State \(E_0\gets1\).
\For{\(j=1,\ldots,n\)}
  \State \(\Prover\) commits to \(p_j\gets \Strat_j(\mathbf R_{<j})\).
  \State $\Verifier$ selects fresh challenge \(R_j\sim\mathcal S\).
  \State \(E_j\gets E_{j-1}p_j(R_j)\).
\EndFor
\State Return \(0\) if \(|E_n|>\tau\), and \(1\) otherwise.
\end{algorithmic}
\end{algorithm}

For a challenge law \(\mathcal S\), horizon \(n\), and threshold \(\tau>0\), write
\begin{align}
 \rho_{\mathcal S}(n,\tau)
   &=\inf_{\Strat\in\mathcal D}
      \Pr[\Disc_{\mathcal S}^{\Strat}(n,\tau)=0]\nonumber\\
 &=\inf_{\Strat\in\mathcal D}
      \Pr\left[\prod_{j=1}^n|p_j(R_j)|>\tau\right]\label{eq:detection}
\end{align}
for the worst-case detection probability over all factor strategies $\Strat \in \mathcal{D}$.
As an example, when \(\Verifier\) samples uniformly from the two Boolean endpoints, the constraint \(L(p_j)=1\) determines the worst-case detection probability exactly.

\begin{lemma}\label{l:boolean-challenges}
Let \(\mathcal S\) be uniform on \(\{-1,1\}\).
For every \(n\ge1\) and \(0<\tau<1\),
\[
 \rho_{\mathcal S}(n,\tau)=2^{-n}.
\]
\end{lemma}
\begin{proof}
Fix a strategy \(\Strat\in\mathcal D\) and its random tape.
After every history, the factor \(p_j\) chosen by \(\Prover\) satisfies
\[
 1=|L(p_j)|
 \le \frac{|p_j(-1)|+|p_j(1)|}{2}
 \le \max\{|p_j(-1)|,|p_j(1)|\}.
\]
Thus, there is always an endpoint \(r_j\) with \(|p_j(r_j)|\ge1\).
Choosing such an endpoint in each successive round gives a sequence
\(\mathbf r\in\{-1,1\}^n\) for which
\[
 |E_n|=\prod_{j=1}^n|p_j(r_j)|\ge1>\tau.
\]
Since \(\Pr(\mathbf R=\mathbf r)=2^{-n}\) for each fixed random tape,
\eqref{eq:detection} gives \(\rho_{\mathcal S}(n,\tau)\ge2^{-n}\).

For equality, \(\Prover\) plays \(p_j(z)=1+z\) in every round.
This factor has endpoint mean one and vanishes at \(-1\).
Therefore, \(|E_n|>\tau\) exactly when \(R_1=\cdots=R_n=1\), an event of probability \(2^{-n}\).
\end{proof}

We next show that a detection in \(\Disc\) forces rejection in the corresponding execution of \(\SumCheck_{\mathcal S}\).

\begin{lemma}[From a sum-check attack to a factor strategy]
\label{l:upper-reduction}
Fix a challenge law \(\mathcal S\). 
For every admissible attack \(\mathcal A\) on \(\SumCheck_{\mathcal S}\) with a \(\NO\) instance, there is a factor strategy \(\Strat_{\mathcal A}\) such that
\[
  \bigl\{\Disc_{\mathcal S}^{\Strat_{\mathcal A}}(n,2\ep)=0\bigr\}
  \subseteq
  \bigl\{\SumCheck_{\mathcal S}(\mathcal A)\to 0\bigr\}.
\]
\end{lemma}

\begin{proof}
Fix \(\mathcal A=(g,H,\Verifier^*,\Prover^*,\Oracle)\). 
For a game of $\Disc$, $\Verifier$ begins by selecting the challenge law $\mathcal{S}$.
To play \(\Strat_{\mathcal A}\), $\Prover$ simulates \(\SumCheck_{\mathcal S}(\mathcal A)\).
Each time $\Disc$ reveals a challenge $R_j$, $\Prover$ uses that same challenge in the simulation of \(\SumCheck_{\mathcal S}(\mathcal A)\).

At the start of round \(j\), the simulation \(\SumCheck_{\mathcal S}(\mathcal A)\) has seen the challenges \(\mathbf R_{<j}\). 
If the incoming \(\SumCheck_{\mathcal S}(\mathcal A)\) discrepancy \(e_{j-1}\) is nonzero, $\Prover$ runs \(\Prover^*\) to obtain the next message \(M_j\).
If \(M_j\) passes the local check, $\Prover$ plays
\[
  p_j=\frac{M_j-T_j}{e_{j-1}}.
\]
Both \(M_j\) and \(T_j\) have degree at most \(2\), and the identity~\eqref{eq:consistency} gives
\[
  L(p_j)
  =\frac{L(M_j)-L(T_j)}{e_{j-1}}
  =\frac{e_{j-1}}{e_{j-1}}=1.
\]
Thus, $p_j$ is a legal move.
The fixed input \(g\), the tape of \(\Prover^*\) shared by the two executions, and the preceding challenges \(\mathbf R_{<j}\) determine all quantities in this choice.
If a local check rejects or the incoming discrepancy is zero, $\Strat_{\mathcal A}$ plays \(p_j\equiv 1\) in this and every remaining round.

Now fix a $\Disc$ play on which $\Verifier$ detects \(|E_n|>2\ep\). 
If the simulated verifier $\Verifier^*$ rejects locally, then $\SumCheck_{\mathcal S}(\mathcal A)\to 0$ already holds.
Otherwise, consider a round with \(e_{j-1}\ne0\). 
Evaluating the choice $p_j$ of $\Prover^*$ at the common challenge $R_j$ gives
\begin{align}
    p_j(R_j)
  =\frac{M_j(R_j)-T_j(R_j)}{e_{j-1}}
  =\frac{s_j-T_j(R_j)}{e_{j-1}}
  =\frac{e_j}{e_{j-1}}. \label{eqn:factor_ratio}
\end{align}
Since the instance $(g,H)$ is false, \(|e_0|=|H-A(g)|\ge1\).
If \(e_j\) were the first zero discrepancy, \eqref{eqn:factor_ratio} gives
\(p_j(R_j)=0\), forcing \(E_n=0\). 
Thus, every discrepancy on this play is nonzero, and the product telescopes:
\[
  E_n=\prod_{j=1}^n p_j(R_j)
     =\prod_{j=1}^n\frac{e_j}{e_{j-1}}
     =\frac{e_n}{e_0}.
\]
It follows that \(|e_n|=|e_0|\,|E_n|>2\ep\). At the terminal check, \(e_n=s_n-g(\mathbf R)\), and the oracle reply satisfies \(|\Oracle(\mathbf R)-g(\mathbf R)|\le\ep\).
Consequently,
\[
  |s_n-\Oracle(\mathbf R)|
  \ge |s_n-g(\mathbf R)|-|\Oracle(\mathbf R)-g(\mathbf R)|
  \ge |e_n|-\ep
  >\ep.
\]
Thus, $\Verifier^*$ rejects ($\SumCheck_{\mathcal S}(\mathcal A)\to 0$) on every play on which $\Disc$ detects.
\end{proof}

\begin{corollary}\label{c:one-run}
For any challenge law \(\mathcal S\), \(\SoundErr(\SumCheck_{\mathcal S})\le1-\rho_{\mathcal S}(n,2\ep)\).
\end{corollary}
\begin{proof}
Fix an attack \(\mathcal A\). Lemma~\ref{l:upper-reduction} and the inequality \eqref{eq:detection} give
\begin{align*}
 \Pr[\SumCheck_{\mathcal S}(\mathcal A)\to0]
 &\ge\Pr[\Disc_{\mathcal S}^{\Strat_{\mathcal A}}(n,2\ep)=0]\\
 &\ge\rho_{\mathcal S}(n,2\ep).
\end{align*}
Taking complements and then the supremum over attacks gives the bound on \(\SoundErr(\SumCheck_{\mathcal S})\).
\end{proof}

\subsection{From one run to a query bound}
Our goal is a protocol with soundness error at most \(\sigma\).
If a single run of \(\SumCheck_{\mathcal S}\) does not achieve this bound, we reduce the error by repetition.
Algorithm~\ref{alg:repetition} runs \(\SumCheck_{\mathcal S}\) up to
\(r\) times on the same claim \(H\) and oracle, using fresh randomness in each run. 
The verifier rejects as soon as any run rejects and accepts if all \(r\) runs accept.

\begin{algorithm}[!htbp]
\caption{\(\SumCheck_{\mathcal S}^{[r]}\)}
\label{alg:repetition}
\begin{algorithmic}[1]
\Statex \textbf{Parameters} A Boolean-sum instance \((g,H)\) for
        \(\mathcal R_n\) and number of repetitions \(r\ge 1\)
\State \(\Verifier\) chooses a challenge law \(\mathcal S\).
\State \(\Prover\) chooses $\SumCheck_{\mathcal S}$ strategy \(\Prover^*\).
\For{\(k=1,\ldots,r\)}
  \State $\Verifier$ initializes fresh instance $\Verifier^*_k$ of $\SumCheck_{\mathcal S}$
  \If{\(\SumCheck_{\mathcal S}(g,H,\Verifier_k^*,\Prover^*,\Oracle) \gets 0 \)}
    \State \Return \(0\).
  \EndIf
\EndFor
\State \Return \(1\).
\end{algorithmic}
\end{algorithm}

\begin{lemma}\label{l:amplification}
For any challenge law \(\mathcal S\) and integer \(r\ge1\), \(\SumCheck_{\mathcal S}^{[r]}\) has perfect completeness, query cap \(r\), and soundness error at most \((1-\rho_{\mathcal S}(n,2\ep))^r\).
\end{lemma}
\begin{proof}
Fix an admissible attack
\(\mathcal A=(g,H,\Verifier^{[r]},\Prover,\Oracle)\) on a \(\NO\)
instance, and write \(\rho=\rho_{\mathcal S}(n,2\ep)\). 
Let \(C_k\) be the event that the first \(k\) runs accept, with \(C_0\) occurring with probability 1.

Fix any history \(h\) in \(C_{k-1}\), including $\Prover$'s state
and random tape.
Run \(k\) is a fresh execution of \(\SumCheck_{\mathcal S}\) on the same instance and oracle, with verifier coins independent of \(h\).
Continuing \(\Prover\) from \(h\) therefore defines a one-run attack.
By Corollary~\ref{c:one-run}, this run accepts with probability at most
\(1-\rho\). 
Averaging over the accepting histories gives
\[
  \Pr(C_k)\le (1-\rho)\Pr(C_{k-1}).
\]
Therefore, since \(\Pr(C_0)=1\),
\[
    \Pr[\SumCheck_{\mathcal S}^{[r]} \gets 1] = \Pr(C_r)\le(1-\rho)^r
\]

On a true instance, Lemma~\ref{l:honest} gives acceptance in every run, thus, perfect completeness is obtained.
Each run uses at most one oracle query, so the query bound is \(r\), attained by the honest execution on a true instance.
\end{proof}

\begin{corollary}\label{c:query-upper}
Let \(\mathcal S\) be a challenge law and suppose \(0<\rho\le\rho_{\mathcal S}(n,2\ep)\). For every \(0<\sigma<1\),
\begin{align*}
 \AQ_{K^n}(\mathcal R_n,b;1,\sigma)
       \le\left\lceil\frac{\log(1/\sigma)}{\rho}\right\rceil.
\end{align*}
\end{corollary}
\begin{proof}
Take \(r=\lceil\log(1/\sigma)/\rho\rceil\) in Algorithm~\ref{alg:repetition}. Since \(1-\rho\le e^{-\rho}\), Lemma~\ref{l:amplification} gives
\begin{align*}
 \SoundErr(\SumCheck_{\mathcal S}^{[r]})
 &\le (1-\rho)^r\le e^{-r\rho}
 \le e^{-\log(1/\sigma)}=\sigma.
\end{align*}
Perfect completeness and query bound \(r\) give \(\AQ_{K^n}(\mathcal R_n,b;1,\sigma)\le r\). 
\end{proof}

\section{Lower bound}\label{sec:lower}
We have bounded the number of queries sufficient for the approximate sum-check reduction to achieve a prescribed soundness error.
We now lower bound the number of queries \emph{any} \((\alpha,\sigma)\)-valid protocol \(\Pi\) must make. 
$\Prover$'s strategy is to make a false instance look like a true one throughout the interaction of~$\Pi$.

Fix a protocol \(\Pi\) with completeness at least \(\alpha\) and its verifier \(\Verifier\).
On the true instance \((0,0)\), completeness gives an honest prover \(\Prover_0\) that achieves acceptance probability at least \(\alpha\) with the zero oracle \(\Oracle_0(x) = 0\). 
To achieve a lower bound, we construct a cheating \(\Prover\) that imitates \(\Prover_0\) on the false instance \((g,0)\) with \(A(g)=1\).
As long as an admissible oracle $\Oracle$ \emph{can} reply zero, $\Verifier$ sees exactly the same messages and replies in the two executions.

To supply the input polynomial $g$ to the false instance, $\Prover$ may sample from any probability law \(\mathcal G\) supported on \(\{g\in\mathcal F_n:A(g)=1\}\).
We refer to this as the \emph{hiding strategy} of $\Prover$.
The input visibility of the hiding strategy at threshold \(\tau>0\) is
\begin{align}
 \pi_{\mathcal G}(\tau)=\sup_{\mathbf z\in K^n}\Pr_{G\sim\mathcal G}(|G(\mathbf z)|>\tau).\label{eq:hiding}
\end{align}
We refer to the event \(|G(\mathbf z)|>\tau\) as a \emph{hit} at \(\mathbf z\). 
At \(\tau=\ep\) a hit rules out an oracle reply of zero. 
\begin{lemma}
Let \(\mathcal G\) be a distribution on  \(\{g\in\mathcal F_n:A(g)=1\}\).
Every protocol \(\Pi\) with completeness at least \(\alpha\) and finite oracle query cap satisfies
\begin{align*}
 \SoundErr(\Pi)\ge \max\{0,\alpha-q(\Pi)\pi_{\mathcal G}(\ep)\}.
\end{align*}
\end{lemma}
\begin{proof}
Let \(\Prover_0\) denote the honest prover strategy on the true $(0,0)$ instance.
By completeness, on the fixed oracle \(\Oracle_0(z)=0\), the probability of acceptance is at least \(\alpha\).
Let $\mathcal{A}_0 = (0,0,\Verifier,\Prover_0, \Oracle_0)$ denote the resulting protocol instance.
For each \emph{fixed} \(g\) in the support of \(\mathcal G\), let the prover algorithm \(\Prover^*\) run \(\Prover_0\) on the messages it receives.
Define a single fixed oracle for \(g\) on every permitted query by
\begin{align*}
 \Oracle_g(z)=
 \begin{cases}
  0,& |g(z)|\le\ep,\\
  g(z),& |g(z)|>\ep .
 \end{cases}
\end{align*}
This function is Borel because \(g\) is continuous, and its pointwise error is at most \(\ep\). 
Thus, \(\mathcal A_g=(g,0,\Verifier,\Prover^*,\Oracle_g)\) is an admissible attack on the false instance \((g,0)\).

To lower bound the soundness error of $\Pi$, we couple the step-by-step protocol executions of $(\Verifier, \Prover_0)$ on $(0,0)$ and $(\Verifier, \Prover^*)$ on $(G,0)$, where $G\sim \mathcal{G}$. 
Fix the random tapes of \(\omega=(\omega_\Verifier,\omega_\Prover)\) of $\Verifier$ and $\Prover$.
The verifier tape $\omega_{\Verifier}$ will be used on both executions of $\Verifier$ and the prover tape $\omega_{\Prover}$ will be used on the execution of $\Prover_0$ and its simulation inside $\Prover^*$.

Draw the input \(G\sim\mathcal G\) independently of $\omega$.
Let \(Y_0,Y_G\in\{0,1\}\) denote the verdicts in, respectively, $\mathcal{A}_0$ and $\mathcal{A}_G$. 
The fixed random tapes $\omega$ determine a fixed query list \(z_1^0(\omega),\ldots,z_{N_0(\omega)}^0(\omega)\) on $\mathcal{A}_0$, with \(N_0(\omega)\le q(\Pi)\). 
Define a hit on this list by the event
\begin{align*}
 B=\{\exists\, i\le N_0(\omega): |G(z_i^0(\omega))|>\ep\}.
\end{align*}
Figure~\ref{fig:coupling} illustrates the first query at which the two executions can diverge.

\begin{figure}[!t]
\centering
\begin{tikzpicture}[x=1cm,y=1cm,font=\small,
  flow/.style={-{Latex[length=1.7mm]},deep,thin},
  box/.style={draw=hairline,rounded corners=1.5pt,align=center,inner sep=5pt},
  message/.style={fill=white,inner sep=2pt,text=ink,align=center}]
\node[box,minimum width=6.6cm,minimum height=1.75cm] at (3.65,.20)
  {Fix the coins of \(\Verifier\) and \(\Prover_0\).\\The exeuction $\Pi(\mathcal{A}_0)$ fixes a query list \(\{z_i^0(\omega)\}\).\\There are \(N_0(\omega)\le q(\Pi)\) oracle calls.};
\node[box,minimum width=6.6cm,minimum height=1.75cm] at (11.05,.20)
  {Construct an attack on a false instance \\ Draw \(G\sim\mathcal G\) independently.\\Use $G$ with \(A(G)=1\) and claim \(H=0\).};
\node[align=center] at (5.65,-1.30)
  {Matching full trace prefix\\while \(|G(z_i^0)|\le\ep\)};
\node[align=center] at (12.55,-1.30)
  {First reference query \(z_k^0\)\\with \(|G(z_k^0)|>\ep\)};
\node[align=left,text width=2.85cm] at (1.4,-2.35)
  {Zero input\\\(g=0,\ H=0\)\\honest \(\Prover_0\)};
\node[align=left,text width=2.85cm] at (1.4,-4.05)
  {Hidden input\\\(g=G,\ H=0\)\\\(\Prover^*\) imitates \(\Prover_0\)};
\node[box,fill=deep!5,minimum width=3.6cm] (zero) at (5.65,-2.35)
  {same exchanged messages\\oracle replies zero};
\node[box,fill=deep!5,minimum width=3.6cm] (hard) at (5.65,-4.05)
  {same exchanged messages\\oracle replies zero};
\draw[flow] (2.9,-2.35)--(zero.west);
\draw[flow] (2.9,-4.05)--(hard.west);
\draw[deep,thin] (zero.east)--node[message,above] {query \(z_k^0\)} (10.0,-2.35);
\draw[deep,thin] (hard.east)--node[message,above] {query \(z_k^0\)} (10.0,-4.05);
\draw[slate!70,dashed] (10.0,-1.85)--(10.0,-4.75);
\node[align=center] at (12.65,-2.35)
  {Reply zero\\Continue execution};
\node[align=center] at (12.65,-4.05)
  {Nonzero reply required\\Later queries may change};
\draw[flow] (10.0,-2.35)--(10.48,-2.35);
\draw[flow] (10.0,-4.05)--(10.48,-4.05);
\end{tikzpicture}
\caption{The zero-input coupling for a fixed protocol \(\Pi\). The tapes \(\omega\) fix the reference trace and its query list, independently of \(G\). Until a reference query detects \(G\), the two full traces coincide. On \(B^c\) the verdicts agree. The prover simulation uses only its own tape and exchanged messages.}\label{fig:coupling}
\end{figure}
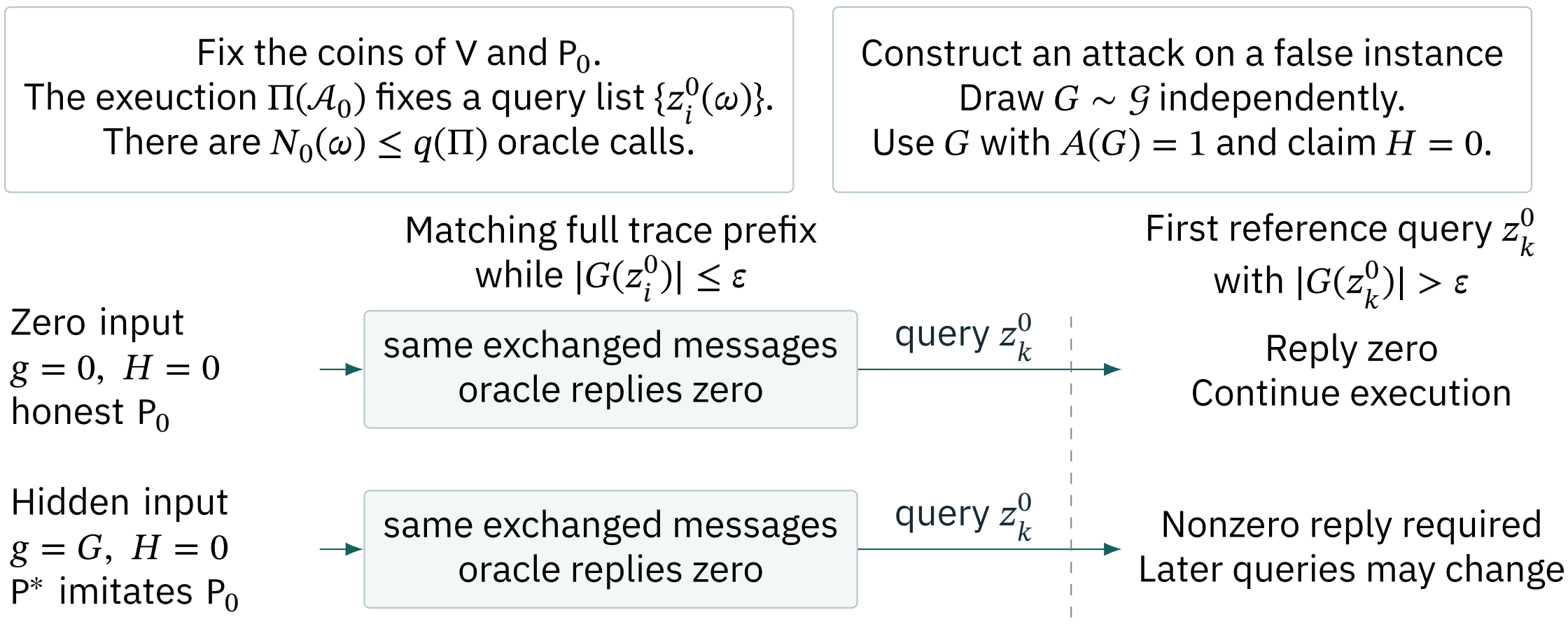

Consider a matching execution prefix for $\Pi(\mathcal{A}_0)$ and $\Pi(\mathcal{A}_G)$.
The public claim, $\omega_{\Verifier}$ and the preceding history determine the same next action in both runs.
If $\Verifier$ requests a message, the simulated $\Prover_0$ (under the supervision of $\Prover^*$) receives the same message as the honest \(\Prover_0\).
As both executions use the same random tape $\omega_{\Prover}$, their replies agree. 
If $\Verifier$ makes a private oracle query, it queries the next point \(z_i^0(\omega)\) in both runs. 
Provided $ z_i^0$ does not hit \(G\), both oracle replies are zero. 
This preserves the matching prefix without $\Prover^*$ seeing the query or its reply. 
Therefore, induction up to the reference verdict gives \(Y_G=Y_0\) on \(B^c\), almost surely by the halting requirement.

Given \(\omega\), each reference point is fixed and \(G\sim \mathcal{G} \perp \omega\).
Applying a union bound over the query list  gives
\begin{align*}
 \Pr[B\mid\omega]&\le\sum_{i=1}^{N_0(\omega)}
     \Pr_{G\sim\mathcal G}(|G(z_i^0(\omega))|>\ep)\\
 &\le N_0(\omega)\pi_{\mathcal G}(\ep) \\
 &\le q(\Pi)\pi_{\mathcal G}(\ep),
\end{align*}
where the second inequality follows from the definition in \eqref{eq:hiding}.
Averaging over all random tapes gives \(\Pr[B]\le q(\Pi)\pi_{\mathcal G}(\ep)\).
Since the verdicts agree on \(B^c\),
\begin{align}
 \Pr[Y_G=1]&\ge\Pr[Y_G=1,B^c]\nonumber \\
 &=\Pr[Y_0=1,B^c] \nonumber\\
 &\ge\Pr[Y_0=1]-\Pr[B] \nonumber\\
 &\ge\alpha-q(\Pi)\pi_{\mathcal G}(\ep). \label{eqn:Yg_lower}
\end{align}
Conditioning on the input \(G=g\), the second execution uses the fixed attack \(\mathcal A_g\). 
Therefore,
\begin{align}
 \Pr[Y_G=1]&=\E_{g\sim\mathcal G}\Pr[\Pi(\mathcal A_g)\to1]\nonumber\\
 &\le\sup_{\mathcal A}\Pr[\Pi(\mathcal A)\to1] \nonumber\\
 &=\SoundErr(\Pi). \label{eqn:Yg_upper}
\end{align}
As \(\SoundErr(\Pi)\ge0\), combining \eqref{eqn:Yg_lower} and \eqref{eqn:Yg_upper} completes the proof.
\end{proof}

\begin{corollary}\label{c:hiding-cap}
For every distribution \(\mathcal G\) supported on \(\{g\in\mathcal F_n:A(g)=1\}\) and every \((\alpha,\sigma)\)-valid protocol \(\Pi\),
\begin{align*}
 \alpha-\sigma\le q(\Pi)\pi_{\mathcal G}(\ep).
\end{align*}
\end{corollary}

For perfect completeness and soundness error \(0<\sigma<1\), Corollaries~\ref{c:query-upper} and~\ref{c:hiding-cap} give the following bounds whenever \(\rho_{\mathcal S}(n,2\ep)>0\).
\begin{align}
 \frac{1-\sigma}{\pi_{\mathcal G}(\ep)}\ \le\ \AQ_{K^n}(\mathcal R_n,b;1,\sigma)\ \le\
       \left\lceil\frac{\log(1/\sigma)}{\rho_{\mathcal S}(n,2\ep)}\right\rceil .\label{eq:query-bridge}
\end{align}
In order to provide a tight characterization of the query complexity of $\mathcal{R}_n$ we require a concrete hiding law $\mathcal{G}$ that maximises the query count and a concrete challenge law $\mathcal{S}$ that minimizes the query count.

\section{Optimal sampling laws}\label{sec:optimization}
The query bounds in \eqref{eq:query-bridge} leave two choices open.
For the upper bound, \(\Verifier\) chooses a challenge law \(\mathcal S\) to make a discrepancy easy to detect.
For the lower bound, \(\Prover\) chooses a hiding law \(\mathcal G\) to make a false instance difficult to distinguish from the zero polynomial.
We show that both choices can be made by optimizing the expected loss of precision in a single random univariate polynomial evaluation.

\subsection{A common loss function}\label{sec:challenge-task}
Fix a query domain \(K\in\{I,\D\}\).
In \(\Disc\), the terminal discrepancy is a product of random univariate polynomial evaluations,
\[
 E_n=\prod_{j=1}^n p_j(R_j).
\]
In $\Disc$, \(\Prover\) fixes \(p_j\in\mathcal P\) before \(\Verifier\) draws the fresh challenge \(R_j\sim\mathcal S\).
To obtain the same product structure for the hiding law $\mathcal{G}$, we let \(\Prover\) sample a multivariate polynomial that is a product of random univariate polynomials. 

Recall that the hiding law \(\mathcal G\) is supported on \(\{g\in\mathcal F_n:A(g)=1\}\).
For this purpose, we restrict the random univariate polynomial factors to the set
\[
 \mathcal P_{\mathrm h}=\{h\in\R[z]:\deg h\le 2,\ L(h)=1,\ \coef h\le2\}.
\]
Let \(\mathcal H\) be a distribution on \(\mathcal P_{\mathrm h}\).
For \(h_1,\ldots,h_n\) drawn independently from \(\mathcal H\),
we define \(\mathcal G\) as the distribution of the resulting polynomial
\[
 G(\mathbf z)=\prod_{j=1}^n h_j(z_j).
\]
Since the polynomial factors use distinct input variables, the Boolean average of $G$ is
\begin{align*}
 A(G)&=2^{-n}\sum_{x_1\in\{-1,1\}}\cdots\sum_{x_n\in\{-1,1\}}\prod_{j=1}^nh_j(x_j)\\
 &=\prod_{j=1}^n\frac{h_j(-1)+h_j(1)}2\\
 &=\prod_{j=1}^n L(h_j)=1.
\end{align*}
Each factor \(h_j\) depends only on the coordinate \(z_j\).
Therefore, the individual degree of $G$ is at most \(2\).
Writing \(h_j(w)=\sum_{k=0}^2 c_{j,k}w^k\), the coefficient of \(\prod_j z_j^{a_j}\) is \(\prod_j c_{j,a_j}\).
Summing over \(\mathbf a\in\{0,1,2\}^n\) gives
\[
 \coef G=\sum_{\mathbf a}\prod_{j=1}^n|c_{j,a_j}|
 =\prod_{j=1}^n\sum_{k=0}^2|c_{j,k}|
 =\prod_{j=1}^n\coef{h_j}\le2^n,
\]
where the last inequality follows from the definition of $\mathcal P_{\mathrm h}$.
Thus, every sample from $\mathcal G$ gives \(G\in\mathcal F_n\) and a false instance \((G,0) \in \NO \).

Consider either random product ($E_n$ or $G(\mathbf z)$) and suppose its current value is \(x\ne0\).
Multiplying this product by a factor \(p(z)\) changes the ratio of its magnitude to the oracle error from \(|x|/\ep\) to \(|xp(z)|/\ep\).
We measure this change by the \emph{loss} in bits of precision,
\[
 \ell(p,z)=\log_2\frac{|x|}{\ep}-\log_2\frac{|xp(z)|}{\ep}
          =-\log_2|p(z)|.
\]
We set \(\ell(p,z)=+\infty\) when \(p(z)=0\).
A finite loss of \(u\) bits multiplies the ratio by \(2^{-u}\).
If \(u>0\), $\Verifier$ needs \(\lceil u\rceil\) additional bits of precision to restore at least the original ratio.
In contrast, if \(u<0\), $\Verifier$ gains \(-u\) bits of precision.

For \(\Verifier\) in \(\Disc\), the total loss against a strategy \(\Strat\) is
\[
 T_{\Verifier}(\Strat)=-\log_2|E_n|
 =-\log_2\prod_{j=1}^n|p_j(R_j)|=\sum_{j=1}^n\ell(p_j,R_j).
\]
Terminal discrepancy detection requires \(|E_n|>2\ep=2^{1-b}\).
Therefore, \eqref{eq:detection} gives
\begin{equation}\label{eq:loss-detection}
 \rho_{\mathcal S}(n,2\ep)=\inf_{\Strat\in\mathcal D}
   \Pr\bigl(T_{\Verifier}(\Strat)<b-1\bigr).
\end{equation}
Similarly, for the hidden input chosen by \(\Prover\), the total loss at a fixed query \(\mathbf z\) is
\[
 T_{\Prover}(\mathbf z)=-\log_2|G(\mathbf z)|
 =-\log_2\prod_{j=1}^n|h_j(z_j)|=\sum_{j=1}^n\ell(h_j,z_j).
\]
As a hit requires \(|G(\mathbf z)|>\ep=2^{-b}\),  \eqref{eq:hiding} gives
\begin{equation}\label{eq:loss-visibility}
 \pi_{\mathcal G}(\ep)=\sup_{\mathbf z\in K^n}
   \Pr\bigl(T_{\Prover}(\mathbf z)<b\bigr).
\end{equation}

\subsection{The precision loss game}\label{sec:law-design}
By~\eqref{eq:query-bridge}, to provide a tight bound of \( \AQ_{K^n}(\mathcal R_n,b;1,\sigma)\), \eqref{eq:loss-detection} implies that \(\Verifier\) wants to keep the total loss below \(b-1\) bits and \eqref{eq:loss-visibility} implies \(\Prover\) wants to raise it to at least \(b\) bits.
We formalize this tension in a zero-sum game \(\Loss\) (Algorithm~\ref{alg:precision-loss}).

The players simultaneously choose their sampling laws.
$\Verifier$ draws a point \(R\sim\mathcal S\) in \(K\), and $\Prover$ independently draws a factor \(h\sim\mathcal H\) in \(\mathcal P_{\mathrm h}\).
We award \(\Prover\) an \(\ell(h,R)\) gain in bits and \(\Verifier\) an \(\ell(h,R)\) loss in bits.
Thus, \(\Prover\) maximizes and \(\Verifier\) minimizes the quantity
\[
 \Phi(\mathcal S,\mathcal H)=\E_{R\sim\mathcal S,\,h\sim\mathcal H}\ell(h,R).
\]

\begin{algorithm}[!t]
\caption{\(\Loss\) on \(K\)}\label{alg:precision-loss}
\centering
\begin{tikzpicture}[
 x=.01\linewidth,y=1cm,font=\small,text=ink,
 stage/.style={anchor=west,align=left,font=\small\bfseries},
 flow/.style={-{Latex[length=1.7mm]},line width=.6pt},
 cell/.style={inner sep=2pt,align=center},
 role/.style={cell,font=\small\bfseries}]
\path[use as bounding box] (0,0) rectangle (100,4.55);
\fill[deep!7] (24,3.75) rectangle (60.8,4.42);
\fill[proofwarm!8] (62.2,3.75) rectangle (99,4.42);
\node[role,deep] at (42.4,4.08) {Verifier \(\Verifier\)};
\node[role,proofwarm] at (80.6,4.08) {Prover \(\Prover\)};
\node[stage] at (0,3.31) {1\enspace Choose};
\node[cell] at (42.4,3.31) {Law \(\mathcal S\) on \(K\)};
\node[cell] at (80.6,3.31) {Law \(\mathcal H\) on \(\mathcal P_{\mathrm h}\)};
\draw[hairline] (1,2.95)--(99,2.95);
\node[stage] at (0,2.52) {2\enspace Draw};
\node[cell] (v) at (42.4,2.52) {\(R\sim\mathcal S\)};
\node[cell] (p) at (80.6,2.52) {\(h\sim\mathcal H\)};
\node[stage] at (0,1.55) {3\enspace Evaluate};
\node[cell,draw=hairline,fill=slate!4,minimum width=.34\linewidth,minimum height=7mm] (val) at (61.5,1.55) {\(u\gets\ell(h,R)=-\log_2|h(R)|\)};
\draw[flow,deep] (v.south) |- (val.west);
\draw[flow,proofwarm] (p.south) |- (val.east);
\node[stage] at (0,.80) {4\enspace Pay};
\node[cell,deep] at (42.4,.80) {\(\Verifier\) receives \(-u\)};
\node[cell,proofwarm] at (80.6,.80) {\(\Prover\) receives \(u\)};
\end{tikzpicture}
\end{algorithm}

For a fixed hiding law \(\mathcal H\), \(\Verifier\) can concentrate its challenge law at any point in \(K\).
The expected loss that \(\Prover\) can guarantee against every such choice is
\[
 v_{\Prover}(\mathcal H)=\inf_{z\in K}\E_{h\sim\mathcal H}\ell(h,z).
\]
For a fixed challenge law \(\mathcal S\), \(\Prover\) can play any \(p\in\mathcal P\) from a strategy in $\Disc$.
Therefore, we measure the guarantee of \(\Verifier\) against this (larger) class by
\[
 v_{\Verifier}(\mathcal S)=\sup_{p\in\mathcal P}\E_{R\sim\mathcal S}\ell(p,R).
\]
For each \(p\), the bound \(|p(z)|\le\coef p\) on \(K\) ensures that the expectation exists, possibly as \(+\infty\).

The following result provides a relation between $v_{\Prover}$ and $v_{\Verifier}$.
\begin{lemma}\label{l:law-comparison}
For every pair $(\mathcal{H},\mathcal{S})$ of strategies in \(\Loss\),
\[
 v_{\Prover}(\mathcal H)\le\Phi(\mathcal S,\mathcal H)\le v_{\Verifier}(\mathcal S).
\]
\end{lemma}
\begin{proof}
We compute the expected payoff in both orders of integration.
For \(h\in\mathcal P_{\mathrm h}\) and \(z\in K\), the coefficient bound gives
\[
 |h(z)|\le\sum_{k=0}^2 |h_k|\,|z|^k\le\coef h\le2,
\]
where \(h_k\) is the coefficient of \(z^k\).
Thus, \(\ell(h,z)\ge-1\) and \(1+\ell(h,z)\) is nonnegative.
By Tonelli's theorem (Fact~\ref{l:tonelli}), integrating over the sample from $\Prover$ gives
\begin{align*}
 1+\Phi(\mathcal S,\mathcal H)
 &=\int_{K\times\mathcal P_{\mathrm h}}(1+\ell(h,z))\,d(\mathcal S\otimes\mathcal H)(z,h)\\
 &=\int_K\left(\int_{\mathcal P_{\mathrm h}}(1+\ell(h,z))\,d\mathcal H(h)\right)d\mathcal S(z)\\
 &=1+\int_K\E_h\ell(h,z)\,d\mathcal S(z)\\
 &\ge 1+\int_K v_{\Prover}(\mathcal H)\,d\mathcal S(z)
 =1+v_{\Prover}(\mathcal H).
\end{align*}
In the reverse order, the inner mean is at most \(v_{\Verifier}(\mathcal S)\) since \(\mathcal P_{\mathrm h}\subseteq\mathcal P\).
Therefore,
\begin{align*}
 1+\Phi(\mathcal S,\mathcal H)
 &=\int_{\mathcal P_{\mathrm h}}\left(\int_K(1+\ell(h,z))\,d\mathcal S(z)\right)d\mathcal H(h)\\
 &=1+\int_{\mathcal P_{\mathrm h}}\E_R\ell(h,R)\,d\mathcal H(h)\\
 &\le 1+\int_{\mathcal P_{\mathrm h}}v_{\Verifier}(\mathcal S)\,d\mathcal H(h)
 =1+v_{\Verifier}(\mathcal S).
\end{align*}
Subtracting one gives the claimed bounds.
\end{proof}

Suppose that the expected losses coincide for a pair of strategies (\(\mathcal S^*\), \(\mathcal H^*\)).
For any alternative strategy pair (\(\mathcal S,\mathcal H\)), two applications of Lemma~\ref{l:law-comparison} give
\[
 v_{\Prover}(\mathcal H)\le\Phi(\mathcal S^*,\mathcal H)\le v_{\Verifier}(\mathcal S^*)
 =v_{\Prover}(\mathcal H^*)\le\Phi(\mathcal S,\mathcal H^*)\le v_{\Verifier}(\mathcal S).
\]
Taking \(\mathcal S=\mathcal S^*\) and \(\mathcal H=\mathcal H^*\) identifies a common expected loss of \(\Phi(\mathcal S^*,\mathcal H^*)\).
The inner inequalities show that neither player can improve its payoff by changing its strategy.
The outer inequalities give optimality against the respective sampling classes of points and factors.

\begin{corollary}\label{c:matching}
If \(v_{\Prover}(\mathcal H^*)=v_{\Verifier}(\mathcal S^*)\), then \((\mathcal S^*,\mathcal H^*)\) is a saddle point of \(\Loss\).
At this saddle point, both players attain optimal play, with
\[
 \max_{\mathcal H}v_{\Prover}(\mathcal H)
 =v_{\Prover}(\mathcal H^*)
 =v_{\Verifier}(\mathcal S^*)
 =\min_{\mathcal S}v_{\Verifier}(\mathcal S).
\]
\end{corollary}

\subsection{Optimal strategies}\label{sec:optimal-laws}
By Corollary~\ref{c:matching}, to establish optimal play in \(\Loss\), it suffices to find opposing strategies with matching expected losses.
Accordingly, we now give a hiding law that makes the expected loss the same at every query point and a challenge law that attains this bound against every factor in the support of the hiding law.

For \(U\) sampled uniformly on the unit circle, the random variable \(A=\Re U\) has the \(\Arcsine\) law on \(I\).
To construct the optimal hiding disribution \(\mathcal H_K^*\), \(\Prover\) draws \(A\sim\Arcsine\) and plays \(h_{K,A}\), where for \(a\in I\),
\[
 h_{K,a}(z)=
 \begin{cases}
   (z^2+1)/2-az, & K=\D,\\[2pt]
   (z-a)^2/(1+a^2), & K=I.
 \end{cases}
\]
The roots of $h_{\D,a}$ are conjugate points on the unit circle with real part \(a\) and the roots of $h_{I,a}$ coincide at \(a\).
In each case the endpoint mean of the sampled univariate polynomial is one.

We define the \emph{precision benchmark} \(\beta_K\) in bits per coordinate by
\[
 \beta_K=
 \begin{cases}
  1, & K=\D,\\
  2\log_2(1+\sqrt2), & K=I.
 \end{cases}
\]
\begin{restatable}{lemma}{proverPayoff}\label{l:prover-payoff}
For \(K\in\{I,\D\}\), the distribution \(\mathcal H_K^*\) is supported on \(\mathcal P_{\mathrm h}\) and, for every \(z\in K\),
\[
 \E_{h\sim\mathcal H_K^*}\ell(h,z)=\beta_K.
\]
\end{restatable}
\proofin{sampling}{prover-payoff}

By Lemma~\ref{l:prover-payoff}, \(v_{\Prover}(\mathcal H_K^*)=\beta_K\).
To match this guarantee, \(\Verifier\) draws a uniform point \(U'\) on the unit circle independently of \(\Prover\).
Writing \(X=\Re U'\), the optimal challenge law \(\mathcal S_K^*\) is the distribution of
\[
 R=
 \begin{cases}
 U', & K=\D,\\[2pt]
 X/\sqrt{2-X^2}, & K=I.
 \end{cases}
\]
On $I$ this distribution moves challenges towards the center.
In \(\Disc\), \(\Prover\) may replace \(h_{K,a}\) by any \(p\in\mathcal P\).
The next result shows that no such choice increases the expected loss beyond \(\beta_K\).

\begin{restatable}{lemma}{verifierPayoff}\label{l:verifier-payoff}
For \(K\in\{I,\D\}\) and every \(p\in\mathcal P\),
\[
 \E_{R\sim\mathcal S_K^*}\ell(p,R)\le\beta_K.
\]
Equality holds for \(p=h_{K,a}\) with any \(a\in I\).
\end{restatable}
\proofin{sampling}{verifier-payoff}

Each \(h_{K,a}\) attains the supremum, so \(v_{\Verifier}(\mathcal S_K^*)=\beta_K\) and Corollary~\ref{c:matching} applies.

\begin{corollary}\label{c:loss-value}
For \(K\in\{I,\D\}\), the pair \((\mathcal S_K^*,\mathcal H_K^*)\) is a saddle point of \(\Loss\).
The law \(\mathcal S_K^*\) minimizes \(v_{\Verifier}\) and \(\mathcal H_K^*\) maximizes \(v_{\Prover}\), with
\[
 v_{\Verifier}(\mathcal S_K^*)=\beta_K=v_{\Prover}(\mathcal H_K^*).
\]
\end{corollary}
\noindent
Table~\ref{tab:witnesses} summarizes the optimal strategies for both domains.
\begin{table}[!t]
\centering
\small
\setlength{\belowbottomsep}{.8ex}
\begin{tabular*}{\linewidth}{@{\extracolsep{\fill}}lccc@{}}
\toprule
Domain \(K\) & \(\Prover\) draws \(h_{K,A}\sim\mathcal H_K^*\) & \(\Verifier\) draws \(R\sim\mathcal S_K^*\) & Loss \(\beta_K\)\\
\midrule
Disk \(\D\) & \(\displaystyle (z^2+1)/2-Az\) & \(U'\) & \(1\)\\[7pt]
Interval \(I\) & \(\displaystyle\frac{(z-A)^2}{1+A^2}\) &
 \(\displaystyle\frac{X}{\sqrt{2-X^2}}\) & \(2\log_2(1+\sqrt2)\)\\[6pt]
\bottomrule
\end{tabular*}\par
\caption{Optimal strategies in \(\Loss\). The points \(U,U'\) are independent and uniform on the unit circle, with \(A=\Re U\) and \(X=\Re U'\).}
\label{tab:witnesses}
\end{table}

\section{Query complexity}\label{sec:products}
We are now in a position to prove the main results (Theorems~\ref{p:one-query}-\ref{th:separation}).
Corollary~\ref{c:loss-value} bounds the expected loss of a strategy in a single coordinate.
To obtain the query complexity of $\mathcal{R}_n$, for a fixed precision $b$, we need the probabilities that the \emph{total} loss, across $n$ executions of $\Loss$, falls below \(b\) bits for a hit and \(b-1\) bits for detection (see~\eqref{eq:loss-detection} and~\eqref{eq:loss-visibility}).
These concentration results are the backbone of the proofs in this section.

\subsection{Proof of Theorem~\ref{p:one-query}}
Fix a query domain \(K\in\{I,\D\}\) and define the \emph{benchmark precision} as \(B=n\beta_K\).
For \(0<\sigma<1\), let \(b(n,\sigma)\) denote the least integer \(b\ge2\) with \(\AQ_{K^n}(\mathcal R_n,b;1,\sigma)\le1\).
The goal of this subsection is a characterization of $b(n,\sigma)$.

To bound \(b(n,\sigma)\) from below, let \(\Prover\) use the product distribution \(\mathcal G_K^*\) induced by \(\mathcal H_K^*\). At each fixed query \(\mathbf z\in K^n\),
Lemma~\ref{l:prover-payoff} gives
\[
 \E T_{\Prover}(\mathbf z)
 =\sum_{j=1}^n\E_{h_j\sim\mathcal H_K^*}\ell(h_j,z_j)
 =\sum_{j=1}^n\beta_K=B.
\]
Further, by Corollary~\ref{c:hiding-cap}, any \((1,\sigma)\)-valid protocol using at most one oracle query must satisfy
\[
 \pi_{\mathcal G_K^*}(2^{-b})\ge 1-\sigma.
\]
Thus, to rule out verification with a single oracle query, it suffices to choose precision $b$ such that even the best choice of query point has hit probability below \(1-\sigma\).
By \eqref{eq:loss-visibility}, a hit requires \(T_{\Prover}(\mathbf z)<b\).
When \(b<B\), the total loss must therefore fall more than \(B-b\) bits below the benchmark.

\begin{restatable}{lemma}{hidingLoss}\label{l:hiding-loss}
Let \(G\sim\mathcal G_K^*\).
For every \(\mathbf z\in K^n\) and \(t>0\),
\[
 \Pr\bigl(T_{\Prover}(\mathbf z)\le B-t\bigr)
 \le \exp\bigl(-\Omega(t^2/n)\bigr).
\]
\end{restatable}
\proofin{complexity}{hiding-loss}

To bound \(b(n,\sigma)\) from above, let \(\Verifier\) use the challenge distribution \(\mathcal S_K^*\) in \(\Disc\).
Fix a strategy \(\Strat\in\mathcal D\) and let \(\mathbf{R}_{<j}\) record the challenges preceding round \(j\).
Since \(\mathbf{R}_{<j}\) determines \(p_j\) and \(R_j\) is drawn independently of this history,
Lemma~\ref{l:verifier-payoff} gives
\[
 \E[\ell(p_j,R_j)\mid\mathbf{R}_{<j}]
 =\E_{R\sim\mathcal S_K^*}\ell(p_j,R)
 \le\beta_K.
\]
Summing these conditional means along any randomly sampled history $\mathbf R \in (\mathcal{S}^*_K)^n$ gives
\[
 T_{\Verifier}(\Strat) = \sum_{j=1}^n\E[\ell(p_j,R_j)\mid\mathbf R_{<j}]
 \le\sum_{j=1}^n\beta_K=B.
\]
Further, by Corollary~\ref{c:one-run}, a single run of \(\SumCheck_{\mathcal S_K^*}\) achieves soundness error at most \(\sigma\) whenever
\[
 \rho_{\mathcal S_K^*}(n,2^{1-b})\ge 1-\sigma.
\]
Since each run uses at most one oracle query, it suffices to select precision $b$ that bounds the probability of missing a discrepancy by \(\sigma\) against every strategy \(\Strat\).
By \eqref{eq:loss-detection}, a missed discrepancy requires \(T_{\Verifier}(\Strat)\ge b-1\).
Therefore, when \(b>B+1\), the total loss must exceed the benchmark by at least \(b-1-B\) bits.

\begin{restatable}{lemma}{challengeLoss}\label{l:challenge-loss}
Let \(K\in\{I,\D\}\).
For every strategy \(\Strat\in\mathcal D\) against
\(\mathcal S_K^*\) and every \(t>0\),
\[
 \Pr\bigl(T_{\Verifier}(\Strat)\ge B+t\bigr)
 \le \exp\bigl(-\Omega(\min\{t^2/n,t\})\bigr).
\]
\end{restatable}
\proofin{complexity}{challenge-loss}
Lemmas~\ref{l:hiding-loss} and~\ref{l:challenge-loss} bound opposite tails of the total loss around the same benchmark.
We now use these bounds to establish necessary and sufficient precisions for verification with a single oracle query.

\begin{proof}[Proof of Theorem~\ref{p:one-query}]
Fix \(1\le\lambda\le n\) and let \(\sigma=2^{-\lambda}\).
For an upper bound on $b(n,\sigma)$, take \(t=C\sqrt{n\lambda}\) for a sufficiently large constant \(C\ge1\).
Since \(\lambda\le n\),
\[
 \min\{t^2/n,t\}
 =\min\{C^2\lambda,C\sqrt{n\lambda}\}
 \ge C\lambda.
\]
Consider a single run of \(\SumCheck_{\mathcal S_K^*}\). 
At precision \(b_+=\lceil B+t\rceil+1\), the soundness error satisfies
\begin{align*}
 \SoundErr(\SumCheck_{\mathcal S_K^*})
 &\le 1-\rho_{\mathcal S_K^*}(n,2^{1-b_+})
 &&\text{by Corollary~\ref{c:one-run}}\\
 &=\sup_{\Strat\in\mathcal D}
   \Pr\bigl(T_{\Verifier}(\Strat)\ge b_+-1\bigr)
 &&\text{by \eqref{eq:loss-detection}}\\
 &\le\sup_{\Strat\in\mathcal D}
   \Pr\bigl(T_{\Verifier}(\Strat)\ge B+t\bigr) \\
 &\le\exp\bigl(-\Omega(\min\{t^2/n,t\})\bigr)
 &&\text{by Lemma~\ref{l:challenge-loss}}\\
 &\le\exp\bigl(-\Omega(C\lambda)\bigr) \\
 &\le 2^{-\lambda}=\sigma,
\end{align*}
where the last inequality follows from our choice of $C$.
By Lemma~\ref{l:honest}, this protocol has perfect completeness.
Since it uses at most one query to detect a $\NO$ discrepancy with sufficient probability,
\[
 \AQ_{K^n}(\mathcal R_n,b_+;1,\sigma)\le1.
\]
Consequently,
\begin{equation}\label{eq:one-query-upper}
 b(n,\sigma)\le b_+\le B+O(\sqrt{n\lambda}).
\end{equation}

For the lower bound, write \(b=b(n,\sigma)\). 
Suppose \(b<B\) and set \(t=B-b\).
Let \(\Pi\) be a \((1,\sigma)\)-valid protocol making at most one oracle query at precision \(b\).
Under the coupling of Section~\ref{sec:lower}, with \(G\sim\mathcal G_K^*\), $\Verifier$'s verdicts on \((0,0)\) and \((G,0)\) agree unless its query hits \(G\).
Perfect completeness and soundness error at most \(\sigma\) require these verdicts to differ with probability at least \(1-\sigma\).
Consequently,
\begin{align*}
 \tfrac12
 &\le 1-\sigma \\
 &\le\pi_{\mathcal G_K^*}(2^{-b})
 &&\text{by Corollary~\ref{c:hiding-cap}}\\
 &=\sup_{\mathbf z\in K^n}
   \Pr\bigl(T_{\Prover}(\mathbf z)<b\bigr)
 &&\text{by \eqref{eq:loss-visibility}}\\
 &=\sup_{\mathbf z\in K^n}
   \Pr\bigl(T_{\Prover}(\mathbf z)<B-t\bigr)\\
 &\le\exp\bigl(-\Omega(t^2/n)\bigr)
 &&\text{by Lemma~\ref{l:hiding-loss}}.
\end{align*}
Taking negative logarithms gives \(t^2/n=O(1)\).
Therefore,
\begin{equation}\label{eq:one-query-lower}
 b(n,\sigma)\ge B-O(\sqrt n).
\end{equation}
This bound also holds trivially when \(b\ge B\).
Combining \eqref{eq:one-query-upper} and
\eqref{eq:one-query-lower}, and using \(\lambda\ge1\), gives
\[
 b(n,2^{-\lambda})
 =n\beta_K+O(\sqrt{n\lambda}).
\]
\end{proof}

\subsection{Proof of Theorem~\ref{th:trade}}
At soundness error \(1/3\), let
\[
 Q_K(n,b)=\AQ_{K^n}(\mathcal R_n,b;1,1/3)
\]
denote the minimum number of queries at precision \(b\). 
Define the \emph{precision deficit} by
\(
 m=(B-b)_+.
\)
For $K\in \{\D,I\}$, we show that \(\log(1+Q_K(n,b))=\Theta(1+m^2/n)\).

To upper bound \(Q_K(n,b)\), we seek to bound the number of repetitions of \(\SumCheck_{\mathcal S_K^*}\) required to achieve soundness error \(1/3\).
By \eqref{eq:query-bridge}, a detection probability of at least
\(\rho>0\) in each run gives
\[
 Q_K(n,b)\le\left\lceil\frac{\log 3}{\rho}\right\rceil.
\]
Thus, it suffices to lower bound the probability of detection against every strategy \(\Strat\in\mathcal D\).

Recall that, over \(n\) rounds of \(\Loss\), \(\Verifier\) gains \(B-T_{\Verifier}(\Strat)\) bits relative to the benchmark.
By \eqref{eq:loss-detection}, detection occurs precisely when
\[
 T_{\Verifier}(\Strat)<b-1
 \quad\Longleftrightarrow\quad
 B-T_{\Verifier}(\Strat)>B-b+1.
\]
Since \(m=(B-b)_+\), a gain of more than \(m+1\) bits suffices for detection at every precision.
The following lemma bounds the probability of such a gain.

\begin{restatable}{lemma}{runGain}\label{l:run-gain}
There are constants \(\delta,C_0,n_0>0\) such that for \(n\ge n_0\) and \(0\le s\le\delta n\), every strategy \(\Strat\) against \(\mathcal S_K^*\) satisfies
\[
 \Pr\bigl(B-T_{\Verifier}(\Strat)>s\bigr)
 \ge e^{-C_0(1+s^2/n)} .
\]
\end{restatable}
\proofin{complexity}{run-gain}

\begin{proof}[Proof of Theorem~\ref{th:trade}]
Following~\eqref{eq:query-bridge}, to bound $Q_K(n,b)$ from below, let \(\Prover\) use the product law \(\mathcal G_K^*\).
When \(b<B\), we have \(m=B-b>0\).
Thus,
\begin{align}
 \pi_{\mathcal G_K^*}(\ep)
 &=\sup_{\mathbf z\in K^n}\Pr\bigl(T_{\Prover}(\mathbf z)<b\bigr)
 &&\text{by \eqref{eq:loss-visibility}}\nonumber\\
 &=\sup_{\mathbf z\in K^n}\Pr\bigl(T_{\Prover}(\mathbf z)<B-m\bigr)\nonumber\\
 &\le e^{-am^2/n}
 &&\text{by Lemma~\ref{l:hiding-loss}} \label{eqn:hit_prob}
\end{align}
for some constant \(a>0\).
When \(b\ge B\), the same bound holds since \(m=0\) and \(\pi_{\mathcal G_K^*}(\ep)\le1\).
At soundness error \(1/3\),~\eqref{eq:query-bridge}and ~\eqref{eqn:hit_prob} give
\begin{align}
 (1+Q_K(n,b))^2
 &\ge4Q_K(n,b)
 \ge\frac{8}{3\pi_{\mathcal G_K^*}(\ep)}
 \ge\tfrac83 e^{am^2/n}. \label{eq:qK_lower}
\end{align}

To bound $Q_K(n,b)$ from above, we show that \(\Verifier\) can choose a challenge distribution \(\mathcal S\) satisfying
\begin{equation}\label{eq:trade-detection}
 \rho_{\mathcal S}(n,2\ep)\ge\exp\bigl(-O(1+m^2/n)\bigr).
\end{equation}
First, suppose that \(n\ge n_0\) and \(m+1\le\delta n\).
Let \(\Verifier\) play \(\mathcal S_K^*\).
Applying Lemma~\ref{l:run-gain} with \(s=m+1\) gives
\begin{align*}
 \rho_{\mathcal S_K^*}(n,2\ep)
 &=\inf_{\Strat\in\mathcal D}\Pr\bigl(T_{\Verifier}(\Strat)<b-1\bigr)
 &&\text{by \eqref{eq:loss-detection}}\\
 &\ge\inf_{\Strat\in\mathcal D}\Pr\bigl(B-T_{\Verifier}(\Strat)>m+1\bigr) \\
 &\ge e^{-C_0(1+(m+1)^2/n)}
 &&\text{by Lemma~\ref{l:run-gain}}\\
 &\ge e^{-3C_0(1+m^2/n)},
\end{align*}
where the last inequality follows by $(m+1)^2\le2m^2+2$.
This proves \eqref{eq:trade-detection} for \(\mathcal S=\mathcal S_K^*\) in this range of parameters.

In the remaining cases, let \(\Verifier\) draw each challenge uniformly from \(\{-1,1\}\).
If \(n<n_0\), then \(n=O(1)\).
Otherwise, \(m+1>\delta n\), so
\[
 n<\frac{(m+1)^2}{\delta^2 n}
 \le\frac{2}{\delta^2}\left(1+\frac{m^2}{n}\right).
\]
Thus, \(n=O(1+m^2/n)\) whenever $\Verifier$ uses random Boolean challenges.
As \(2\ep=2^{1-b}<1\), Lemma~\ref{l:boolean-challenges} gives
\begin{align*}
    \rho_{\mathcal S}(n,2\ep)
    &=2^{-n} \\
    &=\exp(-O(1+m^2/n)).
\end{align*}
This proves \eqref{eq:trade-detection} in the remaining cases.

Under the choice of challenge distribution \(\mathcal S\), \eqref{eq:trade-detection} gives
\begin{align}
 1+Q(n,b)
 &\le1+\left\lceil\frac{\log3}{\rho_{\mathcal S}(n,2\ep)}\right\rceil
 \le\frac{2+\log3}{\rho_{\mathcal S}(n,2\ep)}
 \le\exp\bigl(O(1+m^2/n)\bigr).\label{eq:qK_upper}
\end{align}
Taking logarithms on~\eqref{eq:qK_lower} and~\eqref{eq:qK_upper} yields
\[
 \tfrac12\log(8/3)+\frac{am^2}{2n}
 \le\log(1+Q_K(n,b))\le O(1+m^2/n).
\]
Thus, \(\log(1+Q_K(n,b))=\Theta(1+m^2/n)\).
\end{proof}

\Needspace{7\baselineskip}
\subsection{Proof of Theorem~\ref{th:separation}}\label{sec:degree}
At \(b=2n\), the precision lies strictly between the two precision benchmarks, \(n\beta_{\D}<2n<n\beta_I\).

\begin{proof}[Proof of Theorem~\ref{th:separation}]
On \(\D\), take \(\lambda=\log_2 3\) in Theorem~\ref{p:one-query}.
Since \(\beta_{\D}=1\), for all sufficiently large \(n\),
\[
 b(n,1/3)=n+O(\sqrt n)\le2n.
\]
Every oracle at precision \(2n\) is admissible at precision \(b(n,1/3)\), so \(Q_{\D}(n,2n)\le1\).
Conversely, Corollary~\ref{c:hiding-cap} gives, for every \((1,1/3)\)-valid protocol \(\Pi\),
\[
 \tfrac23\le q(\Pi)\,\pi_{\mathcal G_{\D}^*}(2^{-2n})\le q(\Pi).
\]
This implies $Q_K(n,b)\ge1$.
Thus, \(Q_{\D}(n,2n)=1\).

On \(I\), we have \(\beta_I=2\log_2(1+\sqrt2)>2\).
Thus, the precision deficit is \(m=(\beta_I-2)n\).
By Theorem~\ref{th:trade},
\begin{align*}
 \log(1+Q_I(n,2n))
 &=\Theta(1+m^2/n)\\
 &=\Theta\bigl(1+(\beta_I-2)^2 n\bigr)\\
 &=\Theta(n).
\end{align*}
Exponentiating gives \(Q_I(n,2n)=\exp(\Omega(n))\).
\end{proof}

\section{Related work}\label{sec:scope}

\subsection{Resource trade-offs in verifiable computation}
Interactive proofs can reduce the time or space a verifier needs by allowing it to exchange messages with a prover~\cite{gkr,cty,cmt,thaler}.
The savings depend on how the verifier accesses the input.
For example, on log-space uniform \(\mathrm{NC}\) circuits, Goldwasser, Kalai and Rothblum~\cite{gkr} give a verifier that runs in nearly linear time on an explicit input.
However, with oracle access to the low-degree extension of the input, the verifier runs in polylogarithmic time.
For streamed inputs, Cormode, Mitzenmacher and Thaler~\cite{cmt} trade communication for verifier space for the verification problem matrix-vector multiplication.

In an interactive proof of proximity~\cite{ipp}, the verifier distinguishes strings satisfying a property from those far from it.
For a collection of properties of \(N\)-bit strings, Amit and Goldreich~\cite{amit} prove that \(q\) input queries and \(c\) bits of communication must satisfy \(q+c=\Omega(N/\log N)\), even for a computationally unbounded verifier.
Thus, with unrestricted communication, \(q=O(1)\) suffices at constant relative distance.
The prover can send a candidate string in full, allowing the verifier to check membership and compare the candidate with the input at a constant number of random positions.
The promise \(|H-A(g)|\ge1\) in \(\mathcal R_n\) gives no such guarantee.
For example, \(g(\mathbf x)=\prod_{i=1}^n(1+x_i)\) has Boolean average one but agrees with zero at all but one vertex.
Yet \(g(\mathbf 0)=1\), so a single query off the cube distinguishes the two polynomials.
A lower bound on \(q(\Pi)\) alone must cover every query point in \(K^n\), even if \(\Prover\) sends a complete polynomial description.

Lower bounds for relativized proofs and arguments also exploit the difficulty of distinguishing two oracles~\cite{chiesaliu,bcgrom}.
Barbara, Chiesa and Guan~\cite{bcgrom} change a random oracle at a single location that the verifier is unlikely to query.
In the coupling of Section~\ref{sec:lower}, the oracles $\Oracle_0$ and $\Oracle_G$ agree wherever \(|G(\mathbf z)|\le 2^{-b}\).
Both the precision \(b\) and the domain \(K^n\) determine the points at which \(\Verifier\) can distinguish them.

Information-based complexity studies how the cost of approximation depends on the queries available to an algorithm~\cite{novak,nw16}.
For example, Plaskota and Siedlecki~\cite{plaskota} allow noisy queries to arbitrary bounded linear functionals at a cost that depends on precision.
Since the Boolean average \(A\) is linear, such access would allow \(\Verifier\) to query \(A(g)\) directly.
At \(b=2\), a single reply would lie within \(1/4\) of \(H\) on a \(\YES\) instance and at least \(3/4\) away on a \(\NO\) instance.
At this same precision, Theorem~\ref{th:trade} shows that even with a prover, verification from point evaluations requires exponentially many queries on either domain.

\subsection{Sum-check}

Without a prover, any deterministic algorithm computing the Boolean sum exactly needs \(2^n\) point queries in the worst case~\cite{juma}.
For any set of fewer than \(2^n\) points, even off the cube, Aaronson and Wigderson~\cite{aw09} construct a polynomial of individual degree at most two that vanishes on the set but sums to one on the cube.
In contrast, with a prover, classical sum-check~\cite{lfkn} verifies a claimed Boolean sum with one exact evaluation of \(g\) at a random point over a sufficiently large finite field.
The sum-check reduction underlies protocols for circuit delegation and succinct arguments~\cite{gkr,libra,spartan,thaler25}.

The prover can trade time for space while the verifier still makes one exact query.
Given the \(N=2^n\) Boolean evaluations of a multilinear polynomial, Chiesa et al.~\cite{chiesa} compute the prover's round messages in \(O(kN)\) field operations using \(O(N^{1/k})\) field elements of working space for any integer \(1\le k\le\log_2 N\).
Baweja et al.~\cite{baweja} prove optimality for provers whose table access pattern is independent of the entries and challenges.

The classical sum-check verifier checks the final claim \(s_n\) for equality with the exact oracle reply \(g(\mathbf R)\).
In \(\SumCheck_{\mathcal S}\), the final check passes when \(|s_n-\Oracle(\mathbf R)|\le\ep\).
By \eqref{eq:detectable}, \(|e_n|>2\ep\) forces rejection, but a smaller nonzero discrepancy can escape detection.
A similar attack in quantum verification reduces a discrepancy in a claimed trace below the verifier's tolerance~\cite{aharonovgreen,green}.

\subsection{Approximate arithmetic in verifiable computation}
One way to verify a numerical computation is to specify its rounding rules and prove that the execution followed them.
Examples include quantized neural-network inference~\cite{safetynets,zkcnn}, circuits with rounding gates~\cite{chen}, and proofs of IEEE~754 operations~\cite{ernstberger}.
Garg et al.~\cite{garg} allow each operation to return any value within a prescribed relative error.
In both approaches, bounding the error in the final answer requires analysing how the computation propagates local errors.

Approximate sum-check~\cite{bitan} bounds the probability of accepting a claim far from the true sum.
Das et al.~\cite{wizards} extend this guarantee to layered complex circuits.
They choose tolerances across layers so that a large output error remains detectable at the input layer even when both parties compute approximately.

Bitan et al.~\cite{bitan} use polynomial sublevel sets to bound how often a discrepancy contracts under challenges drawn from a real grid or from complex roots of unity.
They also analyse a real variant in which only the final comparison with \(g(\mathbf R)\) admits a tolerance.

The results in~\cite{bitan} bound the soundness error for a given protocol and challenge law.
For \(\mathcal R_n\), we fix the soundness error and the precision of each oracle reply, then minimize the query count over all valid protocols.
A lower bound on \(Q_I(n,b)\) therefore applies even if \(\Verifier\) changes the challenge law or dispenses with sum-check altogether.
At \(b=2n\) and soundness error \(1/3\), Theorem~\ref{th:separation} gives \(Q_{\D}(n,2n)=1\) and \(Q_I(n,2n)=\exp(\Theta(n))\) for all sufficiently large \(n\).
\section{Conclusion}\label{sec:discussion}
We introduced \aoqp to study the trade-off between oracle precision and query complexity in interactive proofs.
For Boolean polynomial sums, we show that the expected loss \(\beta_K\) at the saddle point of \(\Loss\) determines the one-query precision benchmark in bits per variable.
At soundness error \(1/3\), we give a tight characterization of
the query complexity in terms of the precision deficit
\(m=(n\beta_K-b)_+\),
\[
 \log(1+Q_K(n,b))=\Theta(1+m^2/n).
\]
Consequently, a constant number of queries can compensate for a precision deficit of \(O(\sqrt n)\) bits, while a polynomial number suffices if and only if \(m=O(\sqrt{n\log n})\).

The choice of query domain can therefore have an exponential effect on query complexity.
The precision benchmark is \(n\) bits on the disk and about \(2.54n\) bits on the interval.
Thus, at \(2n\) bits and for sufficiently large \(n\), one disk query suffices, while even an adaptive verifier with unrestricted interaction requires exponentially many interval queries.

Our techniques extend to input polynomials of higher individual degree.
The reductions of Sections~\ref{sec:reductions} and~\ref{sec:lower} continue to apply under the higher degree bound.
To obtain a tight characterization, it remains to identify sampling laws with matching expected losses, as in Corollary~\ref{c:matching}, and to bound deviations of the total loss from the resulting precision benchmark.

\bibliographystyle{plain}
\bibliography{references}

\appendix
\setlength{\abovedisplayskip}{6pt plus 2pt minus 2pt}
\setlength{\belowdisplayskip}{6pt plus 2pt minus 2pt}
\setlength{\jot}{2pt}
\clearpage
\section{Proofs for Section~\ref{sec:optimization}}\label{app:sampling}
We begin with two preliminary results used to establish the expected losses of \(\Prover\) and \(\Verifier\) in \(\Loss\).
Since each linear factor \(z-w\) of a polynomial \(p\) contributes \(-\log_2|z-w|\) to \(\ell(p,z)\), we are interested in the expected logarithmic distance between a random point and a fixed point \(w\in\C\).

\begin{lemma}[Jensen's circle mean {\cite[eqs.~(1)--(2)]{smyth}}]
\label{l:circle-mean}
Let \(U\) be uniform on the unit circle.
For non-zero \(u,v\in\C\), \(\log_2|u+vU|\)
is integrable and
\[
 \E\log_2|u+vU|=\log_2\max\{|u|,|v|\}.
\]
\end{lemma}
Let $U$ be a random variable sampled uniformly from the unit circle.
To evaluate the expected loss of \(\Prover\) on \(I\), we require an analogue of Lemma~\ref{l:circle-mean} for the real part of \(U\).
Let \(A=\Re U\) and, for \(w\in\C\), define
\[
 V(w)=\E\log_2|w-A|.
\]
We firs express \(A-w\) in terms of linear factors in \(U\).
Let \(r_1,r_2\) be the roots of \(z^2-2wz+1\).
Comparing constant coefficients in
\[
 z^2-2wz+1=(z-r_1)(z-r_2)
\]
gives \(r_1r_2=1\).
Thus, \(|r_1||r_2|=1\), and we can always choose a root \(r\in\{r_1,r_2\}\) with \(|r|\ge1\).
The other root is then \(r^{-1}\).
As \(A=\Re U\) and \(|U|=1\), it follows that \(2A=U+\bar U=U+U^{-1}\).
Therefore,
\begin{align*}
 2U(A-w)
 &=U(U+U^{-1}-2w)\\
 &=U^2-2wU+1\\
 &=(U-r)(U-r^{-1}).
\end{align*}
Taking absolute values and using \(|U|=1\) gives
\[
 |A-w|=\tfrac12|U-r|\,|U-r^{-1}|.
\]
Applying Lemma~\ref{l:circle-mean} to each factor, we obtain
\begin{align}
 V(w)
 &=-1+\E\log_2|U-r|+\E\log_2|U-r^{-1}|\nonumber\\
 &=-1+\log_2\max\{1,|r|\}
      +\log_2\max\{1,|r|^{-1}\}\nonumber\\
 &=-1+\log_2|r|\nonumber\\
 &\ge-1,\label{eq:arcsine-mean}
\end{align}
where the last two steps follow from the choice of \(|r|\ge1\).

For \(w\in I\), the quadratic formula gives the roots
\[
 r_{1,2}=w\pm i\sqrt{1-w^2}.
\]
Both lie on the unit circle since
\[
 |r_1|^2=|r_2|^2=w^2+(1-w^2)=1.
\]
Thus, equality holds in \eqref{eq:arcsine-mean}, giving
\[
 V(w)=-1.
\]

To evaluate the contribution of the normalizing factor
\(1+A^2\) in \(h_{I,A}\), observe that \(A\) is real
and hence
\[
 1+A^2=(A-i)(A+i)=|A-i|^2.
\]
It therefore suffices to evaluate \(V(i)\).
For \(w=i\), the quadratic formula gives
\[
 r_{1,2}
 =\frac{2i\pm\sqrt{(2i)^2-4}}{2}
 =i(1\pm\sqrt2).
\]
Choosing \(r=i(1+\sqrt2)\) gives \(|r|=1+\sqrt2>1\).
By \eqref{eq:arcsine-mean},
\[
 V(i)=-1+\log_2(1+\sqrt2).
\]
Consequently,
\begin{align}
 \E\log_2(1+A^2)
 &=\E\log_2|A-i|^2\nonumber\\
 &=2\E\log_2|A-i|\nonumber\\
 &=2V(i)\nonumber\\
 &=2\log_2(1+\sqrt2)-2\nonumber\\
 &=\beta_I-2.\label{eq:interval-mean}
\end{align}

\subsection{Proof of Lemma~\ref{l:prover-payoff}}
\proofanchor{prover-payoff}
\proverPayoff*
\begin{proof}
We first verify that the factors \(\mathcal H_{\D}^*\) and \(\mathcal H_I^*\)  are admissible.
For every \(a\in I\), the polynomials \(h_{\D,a}\) and \(h_{I,a}\) have real coefficients and degree at most two.
On $\D$, \(\coef{h_{\D,a}}=1+|a|\le2\) and
\[
 L(h_{\D,a})=\frac{(1-a)+(1+a)}2=1.
\]
On $I$, the normalizing factor gives
\[
 L(h_{I,a})=\frac{(1-a)^2+(1+a)^2}{2(1+a^2)}=1.
\]
Using \(2|a|\le1+a^2\), we also have
\[
 \coef{h_{I,a}}=\frac{1+2|a|+a^2}{1+a^2}\le2.
\]
Thus, both laws are supported on \(\mathcal P_{\mathrm h}\).

For \(z\in\D\), as \(2A=U+\bar U\) and \(U\bar U=|U|^2=1\), it follows that
\begin{align*}
 2h_{\D,A}(z)
 &=z^2-2Az+1\\
 &=z^2-(U+\bar U)z+U\bar U\\
 &=(z-U)(z-\bar U).
\end{align*}
Since both \(U\) and \(\bar U\) are uniform on the circle, Lemma~\ref{l:circle-mean} gives
\begin{align*}
 \E\ell(h_{\D,A},z)
 &=1-\E\log_2|z-U|-\E\log_2|z-\bar U|\\
 &=1-2\log_2\max\{1,|z|\}=1=\beta_{\D}.
\end{align*}
Finally, for \(x\in I\), equations~\eqref{eq:arcsine-mean} and~\eqref{eq:interval-mean} give
\begin{align*}
 \E\ell(h_{I,A},x)
 &=\E\log_2(1+A^2)-2V(x)\\
 &=(\beta_I-2)+2=\beta_I.\qedhere
\end{align*}
\end{proof}

\subsection{Proof of Lemma~\ref{l:verifier-payoff}}

Before bounding the expected loss of \(\Verifier\), we establish that the logarithms of polynomial evaluations under the optimal challenge distribution are integrable.

\begin{lemma}\label{l:log-integrability}
Let \(p\in\C[z]\) be a nonzero polynomial.
If \(Z\) has any distribution from  \(\{\Arcsine\), \(\mathcal S_{\D}^*\), \(\mathcal S_I^*\}\), then \(\log_2|p(Z)|\) is integrable.
\end{lemma}
\begin{proof}
Write $p$ as
\[
 p(z)=c\prod_{j=1}^k(z-a_j)
\]
for some \(c\ne0\) and \(a_1,\ldots,a_k\in\C\).
Since
\[
 \log_2|p(Z)|
 =\log_2|c|+\sum_{j=1}^k\log_2|Z-a_j|,
\]
it suffices to establish the integrability of \(\log_2|Z-a|\) for every \(a\in\C\).
For \(Z\sim\mathcal S_{\D}^*\), integrability follows directly from Lemma~\ref{l:circle-mean} with \(u=-a\) and \(v=1\).

The remaining distributions are supported on \(I\).
If \(a\notin I\), the function \(z\mapsto\log_2|z-a|\) is continuous on the compact interval \(I\) and hence bounded.
We may therefore assume that \(a\in I\).
For \(Z\sim\Arcsine\), equality in \eqref{eq:arcsine-mean} gives
\[
 \E\log_2|Z-a|=V(a)=-1.
\]
Since \(|Z-a|\le2\), the random variable \(\log_2|Z-a|\) is bounded above and has finite expectation, and is therefore integrable.

It remains to consider \(Z\sim\mathcal S_I^*\).
Recall that \(Z=\phi(X)\) for \(X\sim\Arcsine\), where
\(
 \phi(x)={x}/{\sqrt{2-x^2}}.
\)
We compare the distance \(|Z-a|\) with the distance from \(X\) to the preimage of \(a\) under \(\phi\).
For every \(x\in I\),
\begin{align*}
 \phi'(x)
 &=(2-x^2)^{-1/2}+x^2(2-x^2)^{-3/2}\\
 &=\frac{2}{(2-x^2)^{3/2}}\\
 &\ge\frac{1}{\sqrt2}.
\end{align*}
Thus, \(\phi\) is strictly increasing.
Since \(\phi(-1)=-1\) and \(\phi(1)=1\), there exists a unique \(y\in I\) such that \(\phi(y)=a\).
By the mean value theorem,
\[
 |Z-a|
 =|\phi(X)-\phi(y)|
 \ge\frac{1}{\sqrt2}|X-y|.
\]
Combining this with \(|Z-a|\le2\) and taking logarithms gives
\[
 \log_2|X-y|-\tfrac12
 \le\log_2|Z-a|
 \le1.
\]
The lower bound is integrable by the preceding argument for the \(\Arcsine\) distribution.
Therefore, \(\log_2|Z-a|\) is integrable.
\end{proof}

To bound the expected loss of \(\Verifier\) against an arbitrary \(p\in\mathcal P\), we first reduce the analysis to polynomials of degree at most one.
Since \(\deg p\le2\), we may write
\[
 p(z)=q_1(z)q_2(z),
\]
where \(q_1,q_2\in\C[z]\) have degree at most one.
If \(\deg p\le1\), we take \(q_1=p\) and \(q_2=1\).

\begin{lemma}\label{l:affine-loss}
Let \(f(z)=u+vz\) be nonzero and let
\(R\sim\mathcal S_K^*\).
Then
\[
 2\E\log_2|f(R)|
 \ge\log_2(|u|^2+|v|^2)-\beta_K.
\]
For \(f(z)=z-a\), equality holds (i) on \(\D\), when \(|a|=1\) and (ii) on \(I\), when \(a\in I\).
\end{lemma}
\begin{proof}
By Lemma~\ref{l:log-integrability}, all logarithms of nonzero polynomials evaluated at the challenges below are integrable.
Write \(C=|u|^2+|v|^2\).
On \(\D\), Lemma~\ref{l:circle-mean} gives
\begin{align*}
 2\E\log_2|f(R)|
 &=2\log_2\max\{|u|,|v|\}\\
 &=\log_2\max\{|u|^2,|v|^2\}\\
 &\ge\log_2(C/2)\\
 &=\log_2 C-\beta_{\D}.
\end{align*}
Equality holds when \(|u|=|v|\).

On \(I\), write \(R=X/\sqrt{2-X^2}\) for \(X\sim\Arcsine\).
Since \(R\) is an odd function of \(X\), the distribution of \(R\) is symmetric.
Thus,
\begin{align}
 2\E\log_2|f(R)|
 &=\E\log_2|f(R)|+\E\log_2|f(-R)|\nonumber\\
 &=\E\log_2|f(R)f(-R)|.
 \label{eq:symmetric-loss}
\end{align}
Let
\(
 t={\sqrt2|u|}/{\sqrt C}.
\)
The reverse triangle inequality gives
\begin{align}
 |f(R)f(-R)|
 &=|u^2-v^2R^2|\nonumber\\
 &\ge\bigl||u|^2-|v|^2R^2\bigr|\nonumber\\
 &=\left||u|^2-|v|^2\frac{X^2}{2-X^2}\right|
 \nonumber\\
 &=\frac{\bigl|2|u|^2-(|u|^2+|v|^2)X^2\bigr|}
          {2-X^2}\nonumber\\
 &=C\,\frac{|t^2-X^2|}{2-X^2}\nonumber\\
 &=C\,\frac{|t-X|\,|t+X|}{2-X^2}.
 \label{eq:R-R_bound}
\end{align}
To evaluate the numerator $|t-X||t+X|$, by symmetry of \(X\),
\[
 \E\log_2|t-X|=\E\log_2|t+X|=V(t).
\]
To evaluate the contribution of the denominator $(2-X^2)$, write \(X=\Re U'\) for \(U'\) uniform on the unit circle.
Since \(|U'|=1\), we have
\[
 2-X^2=1+(\Im U')^2.
\]
As \(\Im U'\) also has the \(\Arcsine\) distribution,
\eqref{eq:interval-mean} gives
\[
 \E\log_2(2-X^2)
 =\E\log_2(1+A^2)
 =\beta_I-2.
\]
Taking logarithms and expectations in
\eqref{eq:R-R_bound}, we obtain
\begin{align*}
 2\E\log_2|f(R)|
 &=\E\log_2|f(R)f(-R)|&& \text{by \eqref{eq:symmetric-loss} } \\
 &\ge\log_2 C+2V(t)-\E\log_2(2-X^2) && \text{by \eqref{eq:R-R_bound} }\\
 &=\log_2 C+2V(t)-(\beta_I-2)\\
 &\ge\log_2 C-2-(\beta_I-2) && \text{by \eqref{eq:arcsine-mean}}\\
 &=\log_2 C-\beta_I.
\end{align*}

Finally, suppose \(f(z)=z-a\) for some \(a\in I\).
Since \(a\) and \(R\) are real, the reverse triangle inequality in \eqref{eq:R-R_bound} holds with equality.
Moreover, \(C=1+a^2\), so
\[
 t^2=\frac{2a^2}{1+a^2}\le1.
\]
Hence \(t\in I\) and \(V(t)=-1\) by
\eqref{eq:arcsine-mean}.
Both inequalities are therefore tight.
\end{proof}

\proofanchor{verifier-payoff}
\verifierPayoff*
\begin{proof}
Since \(p\in\mathcal P\) has degree at most two, we may write \(p=f_1f_2\), where \(f_j(z)=u_j+v_jz\) for \(j\in\{1,2\}\).
For each factor, define
\[
 c_j=|u_j|^2+|v_j|^2.
\]
By Lemma~\ref{l:affine-loss}, we have
\[
 2\E\log_2|f_j(R)|\ge\log_2 c_j-\beta_K.
\]
Applying this bound to both factors gives
\begin{align}
 \E\ell(p,R)
 &=-\E\log_2|f_1(R)f_2(R)|\nonumber\\
 &=-\E\log_2|f_1(R)|-\E\log_2|f_2(R)|\nonumber\\
 &\le\tfrac12(\beta_K-\log_2 c_1)
    +\tfrac12(\beta_K-\log_2 c_2)\nonumber\\
 &=\beta_K-\tfrac12\log_2(c_1c_2).
 \label{eq:combined-affine-loss}
\end{align}
It therefore suffices to show that \(c_1c_2\ge1\).

To relate \(c_j\) to the normalization \(L(p)=1\), we evaluate the mean square of \(f_j\) at the Boolean endpoints.
Since \(f_j(z)=u_j+v_jz\), we have
\begin{align*}
 \tfrac12\bigl(|f_j(1)|^2+|f_j(-1)|^2\bigr)
 &=\tfrac12\bigl(|u_j+v_j|^2+|u_j-v_j|^2\bigr)\\
 &=\tfrac12\bigl((u_j+v_j)(\bar u_j+\bar v_j)\\
 &\hspace{3em}+(u_j-v_j)(\bar u_j-\bar v_j)\bigr)\\
 &=\tfrac12\bigl(2|u_j|^2+2|v_j|^2\bigr)\\
 &=|u_j|^2+|v_j|^2\\
 &=c_j.
\end{align*}
Since \(L(p)=1\), Cauchy--Schwarz (Fact~\ref{f:cs}) gives
\begin{align*}
 1
 &=|L(p)|\\
 &=\tfrac12|p(1)+p(-1)|\\
 &=\tfrac12|f_1(1)f_2(1)+f_1(-1)f_2(-1)|\\
 &\le\tfrac12\bigl(|f_1(1)f_2(1)|
                  +|f_1(-1)f_2(-1)|\bigr)\\
 &\le\prod_{j=1}^2
 \left(\frac{|f_j(1)|^2+|f_j(-1)|^2}{2}\right)^{1/2}\\
 &=\sqrt{c_1c_2}.
\end{align*}
Hence \(c_1c_2\ge1\), and substituting into \eqref{eq:combined-affine-loss} gives
\[
 \E\ell(p,R)
 \le\beta_K-\tfrac12\log_2(c_1c_2)
 \le\beta_K.
\]

It remains to establish equality for the factors \(h_{\D,a}\) and \(h_{I,a}\).
First, observe that multiplying an affine factor \(f(z)=u+vz\) by a nonzero constant \(\lambda\) preserves equality in Lemma~\ref{l:affine-loss}.
Indeed,
\[
 2\E\log_2|\lambda f(R)|
 =2\log_2|\lambda|+2\E\log_2|f(R)|,
\]
while
\[
 \log_2(|\lambda u|^2+|\lambda v|^2)
 =2\log_2|\lambda|+\log_2(|u|^2+|v|^2).
\]

On \(\D\), choose \(r\) on the unit circle with \(\Re r=a\).
Since \(r+\bar r=2a\) and \(r\bar r=1\), we have
\begin{align*}
 h_{\D,a}(z)
 &=\tfrac12(z^2-2az+1)\\
 &=\frac{z-r}{\sqrt2}\cdot\frac{z-\bar r}{\sqrt2}.
\end{align*}
Both affine factors attain equality in Lemma~\ref{l:affine-loss}, since \(|r|=|\bar r|=1\).
Moreover,
\[
 c_1=c_2=\tfrac12(1+|r|^2)=1.
\]

On \(I\), we have
\begin{align*}
 h_{I,a}(z)
 &=\frac{(z-a)^2}{1+a^2}\\
 &=\frac{z-a}{\sqrt{1+a^2}}
   \cdot\frac{z-a}{\sqrt{1+a^2}}.
\end{align*}
Both affine factors attain equality in Lemma~\ref{l:affine-loss}, since \(a\in I\).
Again,
\[
 c_1=c_2
 =\frac{a^2}{1+a^2}+\frac{1}{1+a^2}
 =1.
\]
Thus, in both cases, equality holds in
\eqref{eq:combined-affine-loss}, and
\[
 \E\ell(h_{K,a},R)
 =\beta_K-\tfrac12\log_2(1)
 =\beta_K.
\]
\end{proof}

\section{Proofs for Section~\ref{sec:products}}\label{app:complexity}
Recall that \(B=n\beta_K\) is the benchmark precision.
For the proof of Theorem~\ref{p:one-query}, we bound the hit probability \(\pi_{\mathcal G_K^*}(\ep)\) when \(b<B\) and the probability \(1-\rho_{\mathcal S_K^*}(n,2\ep)\) of a missed discrepancy when \(b>B+1\).
To bound the number of required repetitions of \(\SumCheck_{\mathcal S_K^*}\), we also need a lower bound on the detection probability \(\rho_{\mathcal S_K^*}(n,2\ep)\) when \(b\le B\).
We derive all three bounds from the same product of exponential weights.

\subsection{Loss in one coordinate}
For a fixed query \(z\), the numerator of \(h_{K,A}(z)\) is a polynomial in \(A\).
For a fixed factor \(p\), we evaluate \(p\) at \(R\).
In each case we control large losses by bounding the contribution of each root.

\begin{lemma}\label{l:root-probability}
If \(Z\sim \mathsf{Z} \in \{\Arcsine, \mathcal S_I^*,\mathcal S_{\D}^*\}\), then for every \(a\in\C\),
\[
 \E\left(\frac{1+|a|}{|Z-a|}\right)^{1/4}\le4.
\]
\end{lemma}
\begin{proof}
Let \(T\) be uniform on \([0,1]\), so that \(\cos(\pi T)\sim\Arcsine\).
For any \(Z\sim \mathsf{Z} \in \{\Arcsine, \mathcal S_I^*,\mathcal S_{\D}^*\}\) write \(\Re Z=g(\cos(\pi T))\),
where
\begin{align*}
    g(x) = 
    \begin{cases}
      x & \text{if } Z \sim \Arcsine, \mathcal{S}_{\D}^* \\
      x/\sqrt{2-x^2}  & \text{if } Z\sim \mathcal{S}_I^*
    \end{cases}
\end{align*}
Under case \(Z\sim \mathcal S_I^*\), the map \(g(x)=x/\sqrt{2-x^2} \) satisfies
\begin{align}
    g'(x)=\frac{2}{(2-x^2)^{3/2}}\ge\frac1{\sqrt2}. \label{eq:g_deriv}
\end{align}

In both cases, \(g\) is continuous and strictly increasing with \(g(-1)=-1\) and \(g(1)=1\).
Therefore, \(g(I)=I\).
In turn, choose \(s\in[0,1]\) so that \(g(\cos(\pi s))\) is the point of \(I\) closest to \(\Re a\).
As \(\Re Z\in I\), this point lies between \(\Re Z\) and \(\Re a\).
Consequently,
\begin{align*}
 |Z-a|
 &\ge|\Re Z-\Re a|\\
 &\ge|\Re Z-g(\cos(\pi s))|\\
 &=|g(\cos(\pi T))-g(\cos(\pi s))|.
\end{align*}
For both choices of \(g\), we have \(g'(x)\ge1/\sqrt2\) for every \(x\in I\).
Therefore, the mean value theorem gives
\begin{equation}\label{eq:root-cosine}
 |Z-a|\ge\frac1{\sqrt2}
 |\cos(\pi T)-\cos(\pi s)|.
\end{equation}

We now bound the difference between the cosine evaluations.
Let \(d=|T-s|\).
Since \(T,s\in[0,1]\), their midpoint \((T+s)/2\) lies at least \(d/2\) from either endpoint of \([0,1]\).
Consequently,
\[
 \frac{\pi d}{2}
 \le\frac{\pi(T+s)}2
 \le\pi-\frac{\pi d}{2}.
\]
By the symmetry and concavity of sine on \([0,\pi]\),
\begin{equation}\label{eq:sine-symmetry}
 \sin\left(\frac{\pi(T+s)}2\right)
 \ge\sin\left(\frac{\pi d}2\right).
\end{equation}
Moreover, on \([0,\pi/2]\), the sine function lies above the chord joining \((0,0)\) and \((\pi/2,1)\), so
\begin{equation}\label{eq:sine-chord}
 \sin\left(\frac{\pi d}2\right)
 \ge\frac{\pi d}2\ge d.
\end{equation}
Applying the cosine difference identity gives
\begin{align*}
 |\cos(\pi T)-\cos(\pi s)|
 &=2\sin\left(\frac{\pi(T+s)}2\right)
     \sin\left(\frac{\pi d}2\right)\\
 &\ge2\sin^2\left(\frac{\pi d}2\right)
 &&\text{by \eqref{eq:sine-symmetry}}\\
 &\ge2d^2
 &&\text{by \eqref{eq:sine-chord}}.
\end{align*}
Substituting into \eqref{eq:root-cosine} yields
\[
 |Z-a|\ge\frac{2d^2}{\sqrt2}
 =\sqrt2\,|T-s|^2.
\]

Since \(|a|\le |Z-a|+1\), we have almost surely
\[
 \frac{1+|a|}{|Z-a|}\le1+\frac{2}{|Z-a|}
 \le1+\frac{\sqrt2}{d^2}\le\frac{3}{d^2}.
\]
Taking fourth roots and integrating gives
\[
 \E\left(\frac{1+|a|}{|Z-a|}\right)^{1/4}
 \le 3^{1/4}\int_0^1\frac{dt}{\sqrt{|t-s|}}
 =2\cdot3^{1/4}(\sqrt s+\sqrt{1-s})\le4.\qedhere
\]
\end{proof}

\begin{lemma}\label{l:one-coordinate}
For fixed \(z\in K\) and \(h\sim\mathcal H_K^*\), let
\(
 X_1=\ell(h,z).
\)
For fixed \(p\in\mathcal P\) and \(R\sim\mathcal S_K^*\), let
\(
 X_2=\ell(p,R).
\)
For each \(i\in\{1,2\}\), \(X_i\) is integrable and, for \(\alpha=(\log 2)/8\) and constant \(C>0\),
\[
 \E e^{\theta(X_i-\E X_i)}
 \le e^{C\theta^2}
 \quad\text{for }|\theta|\le\alpha.
\]
\end{lemma}
\begin{proof}
Fix \(i\in\{1,2\}\).
Both losses admit the representation
\[
 X_i=-\log_2|q(Z)|+\Delta,
\]
where, for \(A\sim\Arcsine\), the definitions of
\(h_{K,A}\) and \(\ell\) give
\[
 \begin{array}{ccccc}
 \toprule
 i & K & Z & q(w) & \Delta\\
 \midrule
 1 & \D & A & (z^2+1)/2-wz & 0\\
 1 & I & A & (z-w)^2 & \log_2(1+A^2)\\
 2 & \D,I & R & p(w) & 0\\
 \bottomrule
 \end{array}
\]
In each case, \(0\le\Delta\le1\) and \(q\) is a nonzero polynomial of degree at most two.

Write
\[
 q(w)=c\prod_{j=1}^k(w-a_j)
\]
for some \(c\ne0\) and \(0\le k\le2\).
Substituting this factorization gives
\[
 X_i=\Delta-\log_2|c|
 -\sum_{j=1}^k\log_2|Z-a_j|.
\]
Since \(|Z-a_j|\le1+|a_j|\), we can shift \(X_i\) by a constant to make each root's contribution nonnegative.
Define
\begin{align*}
 W
 &=X_i+\log_2\left(|c|\prod_{j=1}^k(1+|a_j|)\right)\\
 &=\Delta+\sum_{j=1}^k
   \log_2\frac{1+|a_j|}{|Z-a_j|}\\
 &\ge0.
\end{align*}
Since \(\alpha=(\log 2)/8\) and \(k\le2\), it follows that
\begin{align}
 \E e^{\alpha W}
 &=\E\left[e^{\alpha\Delta}
   \prod_{j=1}^k
   \left(\frac{1+|a_j|}{|Z-a_j|}\right)^{1/8}\right] \nonumber \\
 &\le 2^{1/8}\E\prod_{j=1}^k
   \left(\frac{1+|a_j|}{|Z-a_j|}\right)^{1/8}
 &&\text{since }\Delta\le1 \nonumber \\
 &\le 2^{1/8}\prod_{j=1}^k
   \left[\E\left(\frac{1+|a_j|}{|Z-a_j|}\right)^{1/4}
   \right]^{1/2}
 &&\text{by Fact~\ref{f:cs}}\nonumber\\
 &\le 2^{1/8}4^{k/2}
 &&\text{by Lemma~\ref{l:root-probability}}\nonumber\\
 &\le5, \label{eq:ethetaW}
\end{align}
where missing factors are taken to be one when \(k<2\).
Since \(0\le\alpha W\le e^{\alpha W}\), it follows that
\[
 0\le\E W\le\frac{5}{\alpha}<\infty.
\]
Thus, \(W\) is integrable and, by implication, so is \(X_i\), as the two differ by a constant.

For \(|\theta|\le\alpha\), the exponential series gives
\begin{align*}
 e^{\theta W}-1-\theta W
 &\le\sum_{r=2}^\infty\frac{|\theta|^rW^r}{r!}\\
 &\le\frac{\theta^2}{\alpha^2}
   \sum_{r=2}^\infty\frac{\alpha^rW^r}{r!}\\
 &\le\frac{\theta^2}{\alpha^2}e^{\alpha W}.
\end{align*}
Taking expectations and using \(1+x\le e^x\), we obtain
\begin{align*}
 \E e^{\theta W}
 &\le1+\theta\E W
     +\frac{\theta^2}{\alpha^2}\E e^{\alpha W}\\
 &\le1+\theta\E W+\frac{5\theta^2}{\alpha^2} 
 && \text{by \eqref{eq:ethetaW}}\\
 &\le\exp\left(\theta\E W+\frac{5\theta^2}{\alpha^2}\right).
\end{align*}
Finally, as \(W-\E W=X_i-\E X_i\),
\begin{align*}
 \E e^{\theta(X_i-\E X_i)}
 &=e^{-\theta\E W}\E e^{\theta W}\\
 &\le e^{-\theta \E W}\E e^{\theta \E W + 5\theta^2/\alpha^2} \\
 &\le\exp\left(\frac{5\theta^2}{\alpha^2}\right).
\end{align*}
Taking \(C=5/\alpha^2\) proves the claim.
\end{proof}

\subsection{Fluctuations over a run}

\begin{lemma}[Jensen's inequality]\label{l:jensen}
Let \(X\) be an integrable random variable.
For every \(\theta\in\mathbb R\),
\[
 e^{\theta\E X}\le\E e^{\theta X}.
\]
\end{lemma}

We use Lemma~\ref{l:one-coordinate} to bound deviations of the total loss from the benchmark \(B=n\beta_K\).
For a fixed query \(\mathbf z\in K^n\), the loss of \(\Prover\) in coordinate \(j\) is
\[
 X_{1,j}=\ell(h_j,z_j).
\]
For a fixed strategy \(\Strat\in\mathcal D\), the loss of \(\Verifier\) in round \(j\) is
\[
 X_{2,j}=\ell(p_j,R_j).
\]
Fix \(i\in\{1,2\}\) and let \(\mathcal F_{j-1}\) denote the history preceding the fresh draw in round \(j\).
Depending on the deviation of interest (which we abstract away for ease of notation), let
\[
 Y_{i,j}=
 \begin{cases}
 X_{i,j}-\beta_K & \text{for excess loss},\\
 \beta_K-X_{i,j} & \text{for gain}.
 \end{cases}
\]
Write \(\mu_{i,j}=\E[Y_{i,j}\mid\mathcal F_{j-1}]\) for the conditional mean of \(Y_{i,j}\),
In either deviation,
\[
 Y_{i,j}-\mu_{i,j}
 =\pm\bigl(X_{i,j}-\E[X_{i,j}\mid\mathcal F_{j-1}]\bigr).
\]

To bound deviations of the total loss, we consider the conditional mean of the exponential weight in round \(j\),
\[
 \psi_{i,j}=\E[e^{\theta Y_{i,j}}\mid\mathcal F_{j-1}].
\]
For \(|\theta|\le\alpha\), it follows that
\begin{align}
 e^{\theta\mu_{i,j}}
 &\le\psi_{i,j}
 &&\text{by Lemma~\ref{l:jensen}}\nonumber\\
 &=e^{\theta\mu_{i,j}}
   \E\bigl[e^{\theta(Y_{i,j}-\mu_{i,j})}
   \mid\mathcal F_{j-1}\bigr]\nonumber\\
 &\le e^{\theta\mu_{i,j}+C\theta^2}
 &&\text{by Lemma~\ref{l:one-coordinate}}.
 \label{eq:conditional-weight}
\end{align}

Since \(\Prover\) may choose \(p_j\) adaptively, \(\psi_{2,j}\) may depend on the preceding challenges.
To account for this dependence, we normalize each exponential weight by its conditional mean and define
\[
 Z_{i,j}=\prod_{k=1}^j\frac{e^{\theta Y_{i,k}}}{\psi_{i,k}}.
\]
The first moment of \(Z_{i,}\) will give upper bounds on the probabilities of a hit and a missed discrepancy.
Its second moment will give the lower bound on detection required under a precision deficit.
For ease of notation, we suppress the index \(i\in\{1,2\}\) and write \(X_j\), \(Y_j\), \(\mu_j\), $\psi_j$ for, respectively, \(X_{i,j}\), \(Y_{i,j}\), \(\mu_{i,j}\) and $\psi_{i,j}$.

\begin{lemma}\label{l:weights}
For \(0<\theta\le\alpha/2\), we have \(\E Z_n=1\) and
\[
 \Pr(Z_n>1/2)\ge\tfrac14 e^{-4Cn\theta^2}.
\]
\end{lemma}
\begin{proof}
Set \(Z_0=1\).
By definition of \(Z_j\),
\[
 Z_j=Z_{j-1}\frac{e^{\theta Y_j}}{\psi_j}.
\]
Thus, as \(Z_{j-1}\) and \(\psi_j\) are determined by \(\mathcal F_{j-1}\), for \(r\in\{1,2\}\) it follows that
\begin{align}
 \E[Z_j^r\mid\mathcal F_{j-1}]
 &=\E\left[
 \frac{Z_{j-1}^r e^{r\theta Y_j}}{\psi_j^r}
 \,\middle|\,\mathcal F_{j-1}\right]\nonumber\\
 &=Z_{j-1}^r
 \frac{\E[e^{r\theta Y_j}\mid\mathcal F_{j-1}]}
      {\psi_j^r}.
 \label{eq:conditional-moments}
\end{align}

For the first moment, taking \(r=1\) in \eqref{eq:conditional-moments} gives
\begin{align*}
 \E[Z_j\mid\mathcal F_{j-1}]
 &=Z_{j-1}
 \frac{\E[e^{\theta Y_j}\mid\mathcal F_{j-1}]}{\psi_j}\\
 &=Z_{j-1}\frac{\psi_j}{\psi_j}
 &&\text{by definition of }\psi_j\\
 &=Z_{j-1}.
\end{align*}
For the second moment, as \(2\theta\le\alpha\), we can apply \eqref{eq:conditional-weight} at both \(\theta\) and \(2\theta\).
Taking \(r=2\) in \eqref{eq:conditional-moments} gives
\begin{align*}
 \E[Z_j^2\mid\mathcal F_{j-1}]
 &=Z_{j-1}^2
 \frac{\E[e^{2\theta Y_j}\mid\mathcal F_{j-1}]}
      {\psi_j^2}\\
 &=Z_{j-1}^2
 \frac{\E[e^{2\theta Y_j}\mid\mathcal F_{j-1}]}
      {\bigl(\E[e^{\theta Y_j}\mid\mathcal F_{j-1}]\bigr)^2}
 &&\text{by definition of }\psi_j\\
 &\le Z_{j-1}^2
 \frac{e^{2\theta\mu_j+4C\theta^2}}
      {\bigl(\E[e^{\theta Y_j}\mid\mathcal F_{j-1}]\bigr)^2}
 &&\text{by \eqref{eq:conditional-weight} at }2\theta\\
 &\le Z_{j-1}^2
 \frac{e^{2\theta\mu_j+4C\theta^2}}
      {(e^{\theta\mu_j})^2}
 &&\text{by \eqref{eq:conditional-weight} at }\theta\\
 &=Z_{j-1}^2 e^{4C\theta^2}.
\end{align*}
By the law of total expectation,
\begin{align*}
 \E Z_j
 &=\E\bigl[\E[Z_j\mid\mathcal F_{j-1}]\bigr]
 =\E Z_{j-1},\\
 \E Z_j^2
 &=\E\bigl[\E[Z_j^2\mid\mathcal F_{j-1}]\bigr]
 \le e^{4C\theta^2}\E Z_{j-1}^2.
\end{align*}
Iterating over the \(n\) rounds yields
\begin{align}
 \E Z_n
 &=\E Z_0=1, \label{eq:zn_fm}\\
 \E Z_n^2
 &\le e^{4Cn\theta^2}\E Z_0^2
 =e^{4Cn\theta^2}. \label{eq:zn_sm}
\end{align}

To lower bound \(\Pr(Z_n>1/2)\), we split the first moment according to whether \(Z_n>1/2\).
By Cauchy--Schwarz (Fact~\ref{f:cs}),
\begin{align*}
 1&=\E Z_n 
 && \text{by \eqref{eq:zn_fm}} \\
 &=\E[Z_n\mathbf1_{\{Z_n\le1/2\}}]
   +\E[Z_n\mathbf1_{\{Z_n>1/2\}}] \\
 &\le\tfrac12+\E[Z_n\mathbf1_{\{Z_n>1/2\}}]\\
 &\le\tfrac12+(\E Z_n^2)^{1/2}
       \Pr(Z_n>1/2)^{1/2}\\
 &\le\tfrac12+e^{2Cn\theta^2}
       \Pr(Z_n>1/2)^{1/2}.
    && \text{by \eqref{eq:zn_sm}}
\end{align*}
Subtracting \(1/2\) and squaring gives
\[
 \tfrac14\le e^{4Cn\theta^2}\Pr(Z_n>1/2).
\]
Rearranging proves the claim.
\end{proof}

We now derive an upper bound on the probability that the accumulated gain or excess loss exceeds \(t\) bits.
Suppose that, in every round \(j\),
\begin{equation}\label{eq:condition}
 \mu_j=\E[Y_j\mid\mathcal F_{j-1}]\le0.
\end{equation}
Subsequently, for \(0<\theta\le\alpha/2\), it follows that
\begin{align*}
 \psi_j
 &\le e^{\theta\mu_j+C\theta^2}
 &&\text{by \eqref{eq:conditional-weight}}\\
 &\le e^{C\theta^2}
 &&\text{by \eqref{eq:condition}}.
\end{align*}
Multiplying over the \(n\) rounds gives
\[
 \prod_{j=1}^n\psi_j
 \le\prod_{j=1}^n e^{C\theta^2}
 =e^{Cn\theta^2}.
\]
Thus,
\begin{align}
 Z_n
 &=\frac{\exp(\theta\sum_{j=1}^nY_j)}
         {\prod_{j=1}^n\psi_j} \nonumber\\
 &\ge\frac{\exp(\theta\sum_{j=1}^nY_j)}
          {e^{Cn\theta^2}}\nonumber\\
 &=\exp\left(\theta\sum_{j=1}^nY_j-Cn\theta^2\right).\label{eq:bound_zn}
\end{align}
Finally, we arrive at the upper bound
\begin{align*}
 \Pr\left(\sum_{j=1}^n Y_j\ge t\right)
 &\le\Pr\left(Z_n\ge e^{\theta t-Cn\theta^2}\right)
 && \text{by \eqref{eq:bound_zn}}\\
 &\le e^{-\theta t+Cn\theta^2}\E Z_n
 &&\text{by Markov's inequality (Fact~\ref{f:markov})}\\
 &=e^{-\theta t+Cn\theta^2}
 &&\text{by Lemma~\ref{l:weights}}.
\end{align*}
For \(t>0\), take
\[
 \theta=\min\left\{\frac{t}{2Cn},\frac{\alpha}{2}\right\}.
\]
Since \(Cn\theta^2\le\theta t/2\), we obtain
\begin{align}
 \Pr\left(\sum_{j=1}^n Y_j\ge t\right)
 &\le e^{-\theta t/2}\nonumber\\
 &=\exp\left(-\min\left\{
 \frac{t^2}{4Cn},\frac{\alpha t}{4}
 \right\}\right).
 \label{eq:exp-tail}
\end{align}

\proofanchor{hiding-loss}
\hidingLoss*
\begin{proof}
Fix \(\mathbf z\in K^n\) and consider the gain \(Y_j=\beta_K-X_{1,j}\).
Since \(h_j\sim\mathcal H_K^*\) is drawn independently of
\(\mathcal F_{j-1}\) and \(z_j\) is fixed,
\begin{align*}
 \mu_j
 &=\E[Y_j\mid\mathcal F_{j-1}]\\
 &=\E[\beta_K-\ell(h_j,z_j)\mid\mathcal F_{j-1}]\\
 &=\beta_K-\E_{h\sim\mathcal H_K^*}\ell(h,z_j)
 &&\text{by independence}\\
 &=\beta_K-\beta_K
 &&\text{by Lemma~\ref{l:prover-payoff}}\\
 &=0.
\end{align*}
Moreover, since \(|h_j(z_j)|\le\coef{h_j}\le2\),
\[
 Y_j=\beta_K+\log_2|h_j(z_j)|
 \le\beta_K+1\le4.
\]
Consequently, since \(Y_j\le4\) for every \(j\),
\begin{align*}
 B-T_{\Prover}(\mathbf z)
 &=n\beta_K-\sum_{j=1}^n\ell(h_j,z_j)
 =\sum_{j=1}^n\bigl(\beta_K-\ell(h_j,z_j)\bigr)
 =\sum_{j=1}^nY_j
 \le\sum_{j=1}^n4=4n.
\end{align*}
Thus, for \(t>4n\), the event \(T_{\Prover}(\mathbf z)\le B-t\) is empty.
For \(0<t\le4n\), we have
\[
 \min\left\{\frac{t^2}{4Cn},\frac{\alpha t}{4}\right\}
 \ge\min\left\{\frac1{4C},\frac{\alpha}{16}\right\}
 \frac{t^2}{n}.
\]
Applying \eqref{eq:exp-tail} gives
\[
 \Pr\bigl(T_{\Prover}(\mathbf z)\le B-t\bigr)
 =\Pr\left(\sum_{j=1}^nY_j\ge t\right)
 \le\exp\bigl(-\Omega(t^2/n)\bigr).
\]
\end{proof}

\proofanchor{challenge-loss}
\challengeLoss*
\begin{proof}
Fix \(\Strat\in\mathcal D\) and consider the excess loss \(Y_j=X_{2,j}-\beta_K\).
Since \(p_j\) is determined by \(\mathcal F_{j-1}\) and \(R_j\sim\mathcal S_K^*\) is drawn independently of this history,
\begin{align*}
 \mu_j
 &=\E[Y_j\mid\mathcal F_{j-1}]\\
 &=\E[\ell(p_j,R_j)-\beta_K\mid\mathcal F_{j-1}]\\
 &=\E_{R\sim\mathcal S_K^*}\ell(p_j,R)-\beta_K
 &&\text{by independence}\\
 &\le\beta_K-\beta_K
 &&\text{by Lemma~\ref{l:verifier-payoff}}\\
 &=0.
\end{align*}
Since \(\mu_j\le0\) at every history, the condition required for \eqref{eq:exp-tail} holds in every round.
Moreover,
\begin{align*}
 T_{\Verifier}(\Strat)-B
 &=\sum_{j=1}^n\ell(p_j,R_j)-n\beta_K\\
 &=\sum_{j=1}^n\bigl(\ell(p_j,R_j)-\beta_K\bigr)\\
 &=\sum_{j=1}^nY_j.
\end{align*}
Thus, applying \eqref{eq:exp-tail} gives
\begin{align*}
 \Pr\bigl(T_{\Verifier}(\Strat)\ge B+t\bigr)
 &=\Pr\left(\sum_{j=1}^nY_j\ge t\right)\\
 &\le\exp\left(-\min\left\{
 \frac{t^2}{4Cn},\frac{\alpha t}{4}
 \right\}\right)\\
 &=\exp\bigl(-\Omega(\min\{t^2/n,t\})\bigr).
\end{align*}
\end{proof}

\subsection{Gain over an adaptive run}

Under a precision deficit (which requires repeated protocol runs to achieve soundness), we need a lower bound on the probability that \(\Verifier\) gains more than \(s\) bits relative to the benchmark.
Taking \(Y_j=\beta_K-X_{2,j} = \beta_K-\ell(p_j,R_j)\), we obtain
\begin{align}
 e^{\theta(B-T_{\Verifier}(\Strat))}
 &=\exp\left(\theta\sum_{j=1}^n
   \bigl(\beta_K-\ell(p_j,R_j)\bigr)\right)\nonumber\\
 &=\exp\left(\theta\sum_{j=1}^nY_j\right)\nonumber\\
 &=\prod_{j=1}^n e^{\theta Y_j}\nonumber\\
 &=\left(\prod_{j=1}^n\frac{e^{\theta Y_j}}{\psi_j}\right)
   \left(\prod_{j=1}^n\psi_j\right)\nonumber\\
 &=Z_n\prod_{j=1}^n\psi_j
 &&\text{by definition of }Z_n.
 \label{eq:gain-weights}
\end{align}
Lemma~\ref{l:weights} gives a lower bound on the probability that \(Z_n>1/2\).
Therefore, by \eqref{eq:gain-weights}, the choice \(0<\theta\le\alpha/2\) such that
\[
 \prod_{j=1}^n\psi_j\ge2e^{\theta s}
\]
at every history, implies that \(B-T_{\Verifier}(\Strat)>s\).

For the gain \(Y_j=\beta_K-\ell(p_j,R_j)\),
Lemma~\ref{l:verifier-payoff} gives
\begin{align*}
 \mu_j
 &=\E[Y_j\mid\mathcal F_{j-1}]\\
 &=\beta_K-\E_{R\sim\mathcal S_K^*}\ell(p_j,R)\\
 &\ge0.
\end{align*}
Thus, by \eqref{eq:conditional-weight},
\[
 \psi_j\ge e^{\theta\mu_j}\ge1.
\]
To establish the required lower bound on the product $\prod \psi_j$, we strengthen this guarantee to \(\psi_j\ge e^{c\theta^2}\) for an absolute constant \(c>0\).
The following lemma achieves this by showing that \(\Verifier\) has a constant probability of gaining a constant number of bits in each round.

\begin{lemma}\label{l:revealing}
Let \(R\sim\mathcal S_K^*\).
There is an absolute constant \(0<c\le1\) such that
for every \(p\in\mathcal P\) and \(0<\theta\le\alpha/2\),
\[
 \E e^{\theta(\beta_K-\ell(p,R))}
 \ge e^{c\theta^2}.
\]
\end{lemma}
\begin{proof}
We first show that there is a constant \(\gamma>0\) such that every \(p\in\mathcal P\) satisfies
\begin{equation}\label{eq:constant-gain}
 \Pr(|p(R)|\ge3/4)\ge\gamma.
\end{equation}
Let \(S\) denote the support of \(R\), which is the unit circle on query domain \(\D\) and the interval \(I\) on query domain \(I\).
For a polynomial \(q\) of degree at most two, define
\[
 \|q\|_S=\max_{z\in S}|q(z)|.
\]
Since \(S\) contains both Boolean endpoints,
\begin{align*}
 1=|L(p)|
 &\le\frac{|p(1)|+|p(-1)|}{2}\\
 &\le\|p\|_S.
\end{align*}
Thus, normalizing \(p\) by \(\|p\|_S\) can only decrease the magnitude of its evaluations.

The unit sphere
\[
 \mathcal Q=\{q:\deg q\le2,\ \|q\|_S=1\}
\]
is compact, since it belongs to a finite-dimensional normed space.
Thus, there exist a collection of polynomials \(q_1,\ldots,q_m\in\mathcal Q\) such that every \(q\in\mathcal Q\) satisfies
\[
 \|q-q_j\|_S\le1/8
\]
for some \(j\in\{1,\ldots,m\}\).

Each \(q_j\) attains absolute value one at some point in \(S\).
By continuity,
\[
 \Pr(|q_j(R)|\ge7/8)>0.
\]
As there are finitely many such polynomials, for sample domain $K\in\{I,\D\}$, define
\[
 \gamma_K=\min_{1\le j\le m}\Pr(|q_j(R)|\ge7/8)>0.
\]
Now take \(q=p/\|p\|_S\) and choose \(q_j\) from the collection with \(\|q-q_j\|_S\le1/8\).
Whenever the random sample reveals \(|q_j(R)|\ge7/8\),
\begin{align*}
 |p(R)|
 &=\|p\|_S|q(R)|\\
 &\ge|q(R)|\\
 &\ge|q_j(R)|-\|q-q_j\|_S\\
 &\ge7/8-1/8=3/4.
\end{align*}
Taking \(\gamma=\min\{\gamma_I,\gamma_{\D}\}\) establishes \eqref{eq:constant-gain}.

Let \(Y=\beta_K-\ell(p,R)\).
Since \(\beta_K\ge1\), whenever \(|p(R)|\ge3/4\),
\[
 Y=\beta_K+\log_2|p(R)|
 \ge1+\log_2(3/4)=\log_2(3/2).
\]
Writing \(\xi=\log_2(3/2)\),
\eqref{eq:constant-gain} therefore gives
\[
 \Pr(Y\ge\xi)\ge\gamma.
\]

For every \(x\in\mathbb R\), we have \(e^x\ge1+x\), and for \(x\ge0\) the exponential series gives \(e^x\ge1+x+x^2/2\).
Consequently,
\[
 e^{\theta Y}
 \ge1+\theta Y+
 \frac{\theta^2\xi^2}{2}\mathbf1_{\{Y\ge\xi\}}.
\]
Taking expectations and using \(\E Y\ge0\) from Lemma~\ref{l:verifier-payoff} gives
\begin{align*}
 \E e^{\theta Y}
 &\ge1+\theta\E Y+
 \frac{\theta^2\xi^2}{2}\Pr(Y\ge\xi)\\
 &\ge1+\frac{\gamma\xi^2\theta^2}{2}.
\end{align*}
Set \(c=\gamma\xi^2/4\).
Since \(0\le c\theta^2\le1\), convexity gives
\[
 e^{c\theta^2}
 \le1+(e-1)c\theta^2
 \le1+2c\theta^2
 \le\E e^{\theta Y}.
\]
\end{proof}

Since Lemma~\ref{l:revealing} holds uniformly over
\(p\in\mathcal P\), its guarantee applies to each
conditional mean \(\psi_j\), even when \(\Prover\)
chooses \(p_j\) adaptively.

\proofanchor{run-gain}
\runGain*
\begin{proof}
Fix \(\Strat\in\mathcal D\) and consider the gain
\[
 Y_j=\beta_K-X_j=\beta_K-\ell(p_j,R_j).
\]
Since \(p_j\) is determined by \(\mathcal F_{j-1}\) and \(R_j\sim\mathcal S_K^*\) is drawn independently of this history, for \(0<\theta\le\alpha/2\) we have
\begin{align*}
 \psi_j
 &=\E[e^{\theta Y_j}\mid\mathcal F_{j-1}]\\
 &=\E[e^{\theta(\beta_K-\ell(p_j,R_j))}
   \mid\mathcal F_{j-1}]\\
 &=\E_{R\sim\mathcal S_K^*}
   e^{\theta(\beta_K-\ell(p_j,R))}
 &&\text{by independence}\\
 &\ge e^{c\theta^2}
 &&\text{by Lemma~\ref{l:revealing}}.
\end{align*}
Multiplying over the \(n\) rounds gives
\[
 \prod_{j=1}^n\psi_j
 \ge\prod_{j=1}^n e^{c\theta^2}
 =e^{cn\theta^2}.
\]
Thus, by \eqref{eq:gain-weights}, it suffices to choose \(\theta\) such that
\[
 cn\theta^2\ge\theta s+\log2.
\]

Set \(\delta=c\alpha/4\) and let \(n_0=\lceil\delta^{-2}\rceil\).
For \(n\ge n_0\) and \(0\le s\le\delta n\), take
\[
 \theta=\frac{s+\sqrt n}{cn}.
\]
Since \(s/n\le\delta\) and \(1/\sqrt n\le\delta\), this choice satisfies
\[
 0<\theta
 =\frac{s/n+1/\sqrt n}{c}
 \le\frac{2\delta}{c}
 =\frac{\alpha}{2}.
\]
Moreover, since \(c\le1\),
\begin{align*}
 cn\theta^2
 &=\theta(s+\sqrt n)\\
 &=\theta s+\frac{s/\sqrt n+1}{c}\\
 &\ge\theta s+1\\
 &>\theta s+\log2.
\end{align*}
Therefore, on the event \(Z_n>1/2\),
\begin{align*}
 e^{\theta(B-T_{\Verifier}(\Strat))}
 &=Z_n\prod_{j=1}^n\psi_j
 &&\text{by \eqref{eq:gain-weights}}\\
 &>\tfrac12 e^{cn\theta^2}\\
 &>\tfrac12 e^{\theta s+\log2}\\
 &=e^{\theta s}.
\end{align*}
Since \(\theta>0\), this implies \(B-T_{\Verifier}(\Strat)>s\).
Consequently,
\begin{align*}
 \Pr\bigl(B-T_{\Verifier}(\Strat)>s\bigr)
 &\ge\Pr(Z_n>1/2)\\
 &\ge\tfrac14 e^{-4Cn\theta^2}
 &&\text{by Lemma~\ref{l:weights}}\\
 &=\exp\left(-\log4-
 \frac{4C(s+\sqrt n)^2}{c^2n}\right)\\
 &\ge\exp\left(-\log4-
 \frac{8C}{c^2}(1+s^2/n)\right),
\end{align*}
where the final inequality uses \((s+\sqrt n)^2\le2s^2+2n\).
Taking \(C_0=\log4+8C/c^2\) gives
\[
 \Pr\bigl(B-T_{\Verifier}(\Strat)>s\bigr)
 \ge e^{-C_0(1+s^2/n)},
\]
as required.
\end{proof}

\end{document}